\documentclass[journal]{IEEEtran}
\ifCLASSINFOpdf
\else
\fi
\usepackage{cite}
\usepackage{amsmath,amssymb,amsfonts}
\usepackage{graphicx}
\usepackage{textcomp}
\usepackage{subfigure}
\usepackage{epstopdf}
\usepackage{cases}
\usepackage[ruled,linesnumbered]{algorithm2e}
\usepackage{amsthm}%it is critical for loading paper to arxiv(provide the proof environment)

\usepackage{booktabs}
\usepackage{threeparttable}
\usepackage{multirow}
\usepackage{xcolor}%use color
\usepackage{diagbox}
\usepackage{tikz}

\newcommand{\tabincell}[2]{\begin{tabular}{@{}#1@{}}#2\end{tabular}}
\newtheorem{theorem}{\textbf{Theorem}}
\newtheorem{lemma}{\textbf{Lemma}}
\newtheorem{assumption}{\textbf{Assumption}}
\newtheorem{proposition}{Proposition}
\newtheorem{remark}{Remark}
\newtheorem{definition}{Definition}

\newtheorem{corollary}{Corollary}

\begin{document}

\title{
Data-driven Safety-critical Control under Additive Disturbances: Safety, Feasibility, and Stability}
\author{Xiaoyu Luo$^\dag$, \IEEEmembership{Member, IEEE}, Berrydal Moshe$^\dag$, \IEEEmembership{Student Member, IEEE}, and Ricardo de Castro$^\dag$, \IEEEmembership{Senior Member, IEEE}

\thanks{$^\dag$: Department of Mechanical and Aerospace Engineering, University of California, Merced, CA, USA. E-mails: \{xiaoyuluo, bmoshe, rpintodecastro\}@ucmerced.edu.}
}

\maketitle

\begin{abstract}
Safety-critical control of unknown nonlinear systems is challenging when actuator-side disturbances compromise prediction accuracy and limited control authority restricts safety enforcement. In this paper, we develop a robust data-driven safety-critical control framework for unknown nonlinear control-affine discrete-time systems subject to bounded additive disturbances. Specifically, we first construct a data-driven one-step predictor incorporating a residual-driven compensation filter to partially compensate for the lumped disturbance arising from actuator-side disturbances and model mismatch. Then, we derive an explicit upper bound on the prediction error in terms of the disturbance bounds and filter parameters, and incorporate it into a robust discrete-time control barrier function (R-DTCBF) condition to establish forward invariance of the safe set under feasible safety corrections, without requiring an exact model, unbiased disturbance estimation, or vanishing prediction errors. Since this condition is generally nonlinear in the control input, we derive conservative affine sufficient conditions for the R-DTCBF constraints and establish necessary and sufficient feasibility criteria for both individual and simultaneous affine safety constraints under box-constrained inputs. Furthermore, we characterize the maximum admissible prediction uncertainty, revealing the interplay among prediction uncertainty, safety requirements, and available control authority. Finally, under a nominal tracking-contraction condition and bounded safety-correction variations, we establish uniform ultimate boundedness of the closed-loop tracking error, explicitly quantifying the effects of prediction uncertainty and safety-filter interventions. Physics-based simulations of a six-joint robotic manipulator validate the effectiveness of the proposed control strategy.  

\end{abstract}

% REQUIRED

\section{Introduction}

\IEEEPARstart{S}{afety-critical} control plays a fundamental role in autonomous and cyber-physical systems, where controllers must accomplish their operational objectives while respecting state and input constraints. Control barrier functions (CBFs) provide a systematic framework for enforcing safety by ensuring the forward invariance of a prescribed safe set \cite{xiao2023safe}. In recent years, CBF-based methods have attracted considerable attention in robotics and autonomous control, where obstacle avoidance, actuator limitations, and interactions with uncertain environments impose stringent safety requirements. Nevertheless, conventional CBF-based control typically relies on sufficiently accurate knowledge of the underlying system dynamics. This requirement becomes restrictive when the dynamics are unknown, unmodeled effects are significant, or the actual actuator input differs from the commanded control.

\subsection{Motivation}
Against this backdrop, recent literature has developed data-driven CBF-based methods that relax the requirement of an accurate system
model~\cite{zheng2024data,vahidi2025safe,khaledi2023data,mitsioni2023safe}.
However, two critical issues deserve further consideration. First, most
data-driven CBF-based approaches assume trustworthy measurements and inputs. When the actuator-side input is corrupted by an unknown additive disturbance, the learned model and its predictions are biased, so enforcing a barrier condition at the predicted state does not guarantee safety of the actual next state. Second, robustification introduces a trade-off between safety and control authority. When  the safety filter modifies the nominal control input to enforce safety constraints, the tracking performance guaranteed by the nominal controller may no longer be preserved. Moreover, in discrete time, the control barrier function is generally nonlinear in the input, even when the prediction from the learned model is input-affine, which complicates feasibility analysis under actuator constraints. 

In this work, we tackle the aforementioned issues by proposing a robust
data-driven safety-critical controller for unknown nonlinear control-affine
discrete-time systems under bounded actuator-side additive disturbance. Towards this goal, we combine an incremental data-driven predictor, built on the dynamic linearization technique~\cite{hou2013model}, with a residual-driven compensation filter, and incorporate the prediction uncertainty explicitly into a robust discrete-time CBF condition.

\begin{table*}[t]
\caption{Comparison of our work with representative safety-critical control approaches}
  \vspace{-0.1cm}
		\label{table1:comparison}
		\vspace{-10pt}
		\begin{center}
			\begin{threeparttable}
			\begin{tabular}{c c c c c c c}
				%\hline
				\specialrule{0.15em}{3pt}{3pt}
				  \textbf{Works} &
                  Zhang~\cite{zhang2025safe} & Khaledi~\cite{khaledi2023data} & 
				Freire~\cite{freire2024building} & 
				Zheng~\cite{zheng2024data} & Vahidi~\cite{vahidi2025safe} &  
				 \textbf{Our work}  \\

                \specialrule{0.05em}{3pt}{3pt}
				\textbf{\tabincell{c}{Discrete-time Systems}}  & N/A (continuous-time) & $\checkmark$  & $\checkmark$  & $\checkmark$  & $\checkmark$  &  $\checkmark$  \\

                \specialrule{0.05em}{3pt}{3pt}
                \textbf{\tabincell{c}{Nonlinear Systems}}  & $\checkmark$ & N/A (linear) & $\checkmark$ & $\checkmark$ & $\checkmark$ &  $\checkmark$  \\

                     \specialrule{0.05em}{3pt}{3pt}
				\textbf{\tabincell{c}{Bounded Disturbances}}  & $\checkmark$  & N/A & $\checkmark$ &  $\checkmark$  & $\checkmark$  & $\checkmark$ \\

				\specialrule{0.05em}{3pt}{3pt}
				\textbf{\tabincell{c}{Data-driven Control}} & N/A &  $\checkmark$ & N/A &  $\checkmark$ & $\checkmark$  &  $\checkmark$ \\
				
				% \specialrule{0.05em}{3pt}{3pt}
				% \textbf{\tabincell{c}{Control Objective}}  & \tabincell{c}{Safety \\ \& stability } & \tabincell{c}{Safe predictive\\control}& \tabincell{c}{Robust CBF\\ construction} & \tabincell{c}{Safe \\stabilization} & \tabincell{c}{Safe predictive\\tracking} & \tabincell{c}{Safe trajectory \\tracking} \\

                \specialrule{0.05em}{3pt}{3pt}
				\textbf{\tabincell{c}{Safety Guarantees}}  & $\checkmark$ & $\checkmark$ &  $\checkmark$  & $\checkmark$ & $\checkmark$ & $\checkmark$ \\

                \specialrule{0.05em}{3pt}{3pt}
				\textbf{\tabincell{c}{Feasibility Guarantees}}  &$\checkmark$ & $\checkmark$ & $\checkmark$ (linear)  & N/A & N/A & $\checkmark$ \\

                 \specialrule{0.05em}{3pt}{3pt}
				\textbf{\tabincell{c}{Explicit Tracking-Error Bound}}  & N/A & N/A & N/A  & N/A & N/A &   $\checkmark$ \\

                \specialrule{0.05em}{3pt}{3pt}
				\textbf{\tabincell{c}{High-fidelity Simulation  Validation}}  & N/A  & N/A  & N/A  & N/A  & N/A  &   $\checkmark$ \\

				% \specialrule{0.05em}{3pt}{3pt}
				% \textbf{\tabincell{c}{Approach\\}}  & \tabincell{c}{RMOAS-based\\ robust CBFs} & \tabincell{c}{Sum-of-Squares \\method} &  \tabincell{c}{STF-based\\concurrent learning} &  \tabincell{c}{Behavior \\systems theory} &  \tabincell{c}{Extended \\Kalman filter} & \tabincell{c}{Robust data-driven\\DTCBF filtering}\\
				\specialrule{0.15em}{3pt}{3pt}
			\end{tabular}

	\end{threeparttable}
    \end{center}		
	\end{table*}
    \vspace{-0.3cm}

 \subsection{Contributions}
	The main contributions are summarized as follows.
	\begin{itemize}
		 \item We develop a robust data-driven safety-critical control framework for unknown nonlinear control-affine discrete-time systems subject to bounded additive disturbances. By integrating an incremental one-step predictor with a residual-driven compensation filter, we derive an explicit prediction-error bound that accounts for disturbance magnitude, disturbance variation, and model mismatch. This bound is incorporated into a robust discrete-time CBF condition to establish forward invariance of the safe set under feasible safety corrections, without requiring an exact system model, unbiased disturbance estimation, or vanishing prediction errors.
		\item We characterize the feasibility of robust discrete-time CBF constraints under bounded control inputs. By linearizing the barrier functions and explicitly bounding their Taylor remainders, we derive conservative affine sufficient conditions for robust safety. Necessary and sufficient feasibility criteria are established for both individual and simultaneous affine safety constraints under box-constrained inputs. Furthermore, we characterize the maximum admissible prediction uncertainty, providing a quantitative relationship among prediction uncertainty, safety requirements, and available control authority.
		\item We establish an explicit tracking-error bound for the safety-filtered data-driven closed-loop system under a nominal practical contraction condition. The bound explicitly reveals how prediction uncertainty, nominal tracking imperfection, and safety intervention affect closed-loop tracking. Physics-based simulations of a six-joint robotic manipulator demonstrate the effectiveness of the proposed framework under additive disturbances, actuator degradation, and unexpected payload changes through comparisons with a standard CBF-based controller.
	\end{itemize}
     Compared to our preliminary work \cite{luo2026resilient}, which focuses on data-driven safety enforcement under bounded actuator attacks, this paper substantially extends the theoretical framework by investigating the interplay among prediction uncertainty, safety feasibility, and closed-loop tracking stability. Specifically, we derive conservative affine sufficient conditions for the robust discrete-time CBF constraints, establish necessary and sufficient feasibility criteria for individual and simultaneous affine safety constraints under bounded control inputs, and characterize the maximum admissible prediction uncertainty. Furthermore, we establish uniform ultimate boundedness of the closed-loop tracking error by explicitly accounting for prediction uncertainty and safety-filter interventions. The numerical validation is also extended to physics-based simulations of a six-joint robotic manipulator under diverse disturbances and model uncertainties.
 
\subsection{Paper organization}
	The rest of the paper is organized as follows. Section \ref{secII} reviews the related works. Section \ref{secIII} introduces the system and disturbance model and formulates the robust control problem. Section \ref{secIV} designs the robust data-driven safety-critical control strategy, and Section \ref{secV} analyzes its feasibility and stability. Simulations on a six-joint manipulator are presented in Section \ref{secVI}. Finally, we conclude our work in Section \ref{secVII}.
 % \textbf{Notations.} Let $\mathbb{R}$, $\mathbb{N}$ denote the set of real numbers, the set of integers, respectively.

\section{Related work}\label{secII}
Existing safety-critical control strategies can be divided into several streams,
depending on how they treat the system model and the data.

\textbf{Model-based discrete-time and robust CBFs.} CBFs are well established for
continuous-time systems~\cite{ames2016control,ames2019control,xiao2023safe}, and have been extended to
discrete-time systems~\cite{agrawal2017discrete,ahmadi2019safe,jian2023dynamic}.
Robustness to bounded disturbance has been addressed by constructing robust CBFs
from robust maximal output admissible sets~\cite{freire2024building}, by
adaptive barrier functions with parameter adaptation~\cite{lopez2020robust}, and
under attacks and faults~\cite{liu2025resilient,dong2025robust,zhang2025safe}.
When the disturbance is bounded and the model structure is known, these works
provide safety guarantees. However, when the model is unknown or changes online,
these approaches cannot be applied directly.

\textbf{Data-driven safety certification and predictive control:} 
For linear systems, \cite{khaledi2023data} integrated control barrier certificates into a predictive control framework based on behavioral systems theory. For nonlinear discrete-time system, \cite{zheng2024data} certified safe stabilization via sum-of-squares,
and related approaches include high-order iterative CBFs~\cite{dong2024data}, safe data-driven model predictive control~\cite{mitsioni2023safe}, safe control for polynomial systems~\cite{luppi2024data}, density-function-based synthesis~\cite{zheng2023robust}, and conformal robustness~\cite{hsu2025statistical}.  Vahidi \emph{et al.}  \cite{vahidi2025safe}
combined spatial-temporal-filter concurrent learning with robust CBF-based
predictive control to address external disturbances. These studies demonstrate several ways to incorporate safety into data-driven control, with different requirements on system structure, available data, and certificate construction. Despite the above progress, these data-driven CBF-based methods either require structural knowledge (linearity, polynomial form, a known input
matrix) or trustworthy inputs, and none provides an explicit relationship between the
data-driven prediction error and the safety margin for a fully unknown control-affine system. Moreover, they do not explicitly address the impact of cyberattacks \cite{luo2024submodularity} and faults on safety guarantees since attacks and faults may corrupt measured outputs or control inputs \cite{luo2023secure}, thereby directly affecting the learned model, prediction accuracy, and safety. 

\textbf{Data-driven predictors and disturbance compensation.} Model-free adaptive control and dynamic linearization yield an incremental input-state model using only input-output data~\cite{hou2013model,hou2019model}, and have been used
for formation control under sensor faults~\cite{xiong2021data}. Data-driven disturbance observers estimate unmodeled forces from residuals~\cite{della2020data}. These works focus on tracking and stability, and do not consider safety guarantee.

\textbf{Feasibility of CBF-based safety filters.} Input constraints can make the CBF constraint incompatible with the admissible control input set, i.e., the set of control inputs satisfying the prescribed actuator limits, making feasibility a central concern.  For linear systems, \cite{khaledi2023data} establishes recursive feasibility within a data-driven predictive framework with barrier certificates. For continuous-time nonlinear systems under faults and attacks, \cite{zhang2025safe} provides conditions for verifying the feasibility of the CBF-based safety filter, and feasibility conditions have also been derived for finite-time convergent CBFs~\cite{li2026finite}. As summarized in  Table~\ref{table1:comparison}, existing feasibility analysis largely rely on linear dynamics, knowledge of a continuous-time system model, or the absence of input-side disturbances. Consequently, the feasibility of robust discrete-time CBF conditions with safety margins determined by data-driven prediction-error bounds remains largely unexplored for unknown nonlinear control-affine systems.

In this work, we tackle prediction uncertainty, input-constrained safety enforcement, and tracking performance for unknown discrete-time nonlinear systems. Our work relaxes the requirement of the known model and trustworthy inputs, and provides a new perspective on how prediction-error bounds determine safety margins and feasibility.
%%%

\section{Problem formulation}\label{secIII}
    \subsection{System Dynamic Model}
\begin{figure}[t]
    	\centering
    	\includegraphics[width=0.45\textwidth]{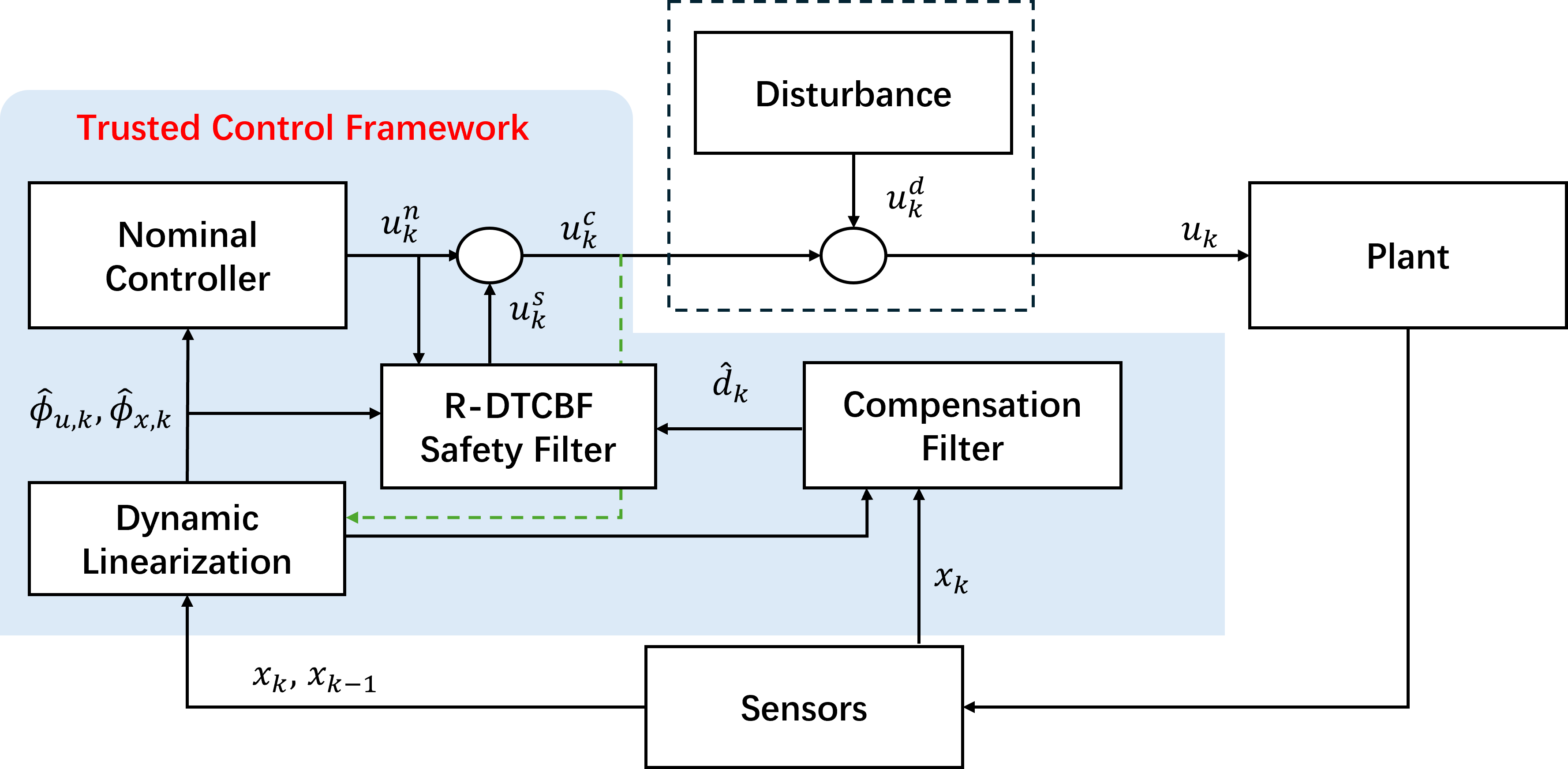}
    	\caption{ Architecture of the proposed robust data-driven safety-critical control framework using measured state and commanded input data.}
    	\label{disturbance-diagram}
    	\vspace*{-10pt}
    \end{figure}

    Consider a discrete-time control-affine dynamical system
    \begin{align}\label{eq:system}
    x_{k+1}=f(x_k) + g(x_k)u_k
    \end{align}
	where $x_k\in \mathcal{X} \subset \mathbb{R}^{n}$ is the system state at time step $k$, $u_k\in \mathcal{U} \subset \mathbb{R}^{m}$ is the system input, and local Lipschitz functions $f(\cdot)$ and $g(\cdot)$ are unknown. The sets $\mathcal{X}$ and $\mathcal{U}$ denote the operation domain of the system state and the control input, respectively. The control input $u_k$ is composed of three items, i.e.,
    \begin{align}\label{eq:control-input}
        u_k = u_k^n + u_k^s + u_k^d,
    \end{align}
    where $u_k^n$ is the nominal control input, $u_k^s$ is the system safety filter control, and $u_k^d$ is the unknown actuator-side additive disturbance. The additive disturbance may arise from the additive noise or external attacks, and the actuator control architecture is shown in Fig.~\ref{disturbance-diagram}. Without disturbance and safety filter, we have $u_k^d=u_k^s=0$, and $u_k=u_k^n$ is the disturbance-free nominal control input. We further denote by $u_k^c:=u_k^n+u_k^s$ the commanded control input, which is directly available to the controller.

    \begin{assumption}\label{ass2}
		If $u_k^d$ is generated by the attacker, the attacker cannot tamper with the internal computation and parameters of the nominal controller $u_k^n$ and the safety filter $u_k^s$.
	\end{assumption}

    \begin{assumption}\label{ass3}
		The capability of the additive disturbance is limited. Concretely, 1) bounded additive disturbance: $u_k^d \in \mathcal{U}^d=\{u_k^d:\|u_k^d\|\leq u_{\max}^d\}$ for all $k\in \mathbb{N}$, where $u_{\max}^d$ is the upper bound of additive disturbance; 2) bounded disturbance variation: $\|u_{k}^d-u_{k-1}^d\|\leq \Delta u_{\max}^d$ for all $k\geq0$.  
	\end{assumption}
    \begin{remark}
        Assumption \ref{ass2} represents a decoupled control architecture where the nominal controller and safety filter is executed in a trusted environment. This ensures a last line of defense that remains invariant to adversarial intrusions. Assumption \ref{ass3} characterizes a resource-limited additive disturbance, which is common to show that the additive disturbance is bounded \cite{dai2020robust,luo2024submodularity,lu2024robust}. Specifically, the bounded disturbance variation is not only physically reasonable, but also technically required for the subsequent compensation filter in Section \ref{secIV}.
    \end{remark}
\subsection{Discrete-time CBF}
     A system is safe if the system state satisfies forward invariant property, that is, $\forall x_0 \in \mathcal{X}_s \Rightarrow x_k \in \mathcal{X}_s, \forall k\in \mathbb{N}$. We call $\mathcal{X}_s$ as the safe set defined by a function $h: \mathbb{R}^{n}\rightarrow \mathbb{R}$:
\begin{align}\label{eq:safe-set}
    \mathcal{X}_s: = \{x_k\in  \mathcal{X} \subset \mathbb{R}^{n}: h(x_k)\geq 0\}.
\end{align}
We assume that the safe set $\mathcal{X}_s$ is compact, i.e., the set $\mathcal{X}_s$ is closed and bounded, and denote the Lipschitz constant of function $h$ on the set $\mathcal{X}$ by $L_h$, which satisfies
\begin{align}\label{eq:h}
    |h(x_{k_2})-h(x_{k_1})| \leq L_h \|x_{k_2}-x_{k_1}\|, \quad \forall x_{k_1}, x_{k_2}\in \mathcal{X}.
\end{align}

\begin{definition}[Discrete-time Control Barrier Function\cite{agrawal2017discrete,ahmadi2019safe,jian2023dynamic}]\label{eq:definition1}
    For the discrete-time system \eqref{eq:system} without disturbance, the function $h:\mathbb{R}^n \rightarrow \mathbb{R}$ is called a discrete-time control barrier function for the safe set \eqref{eq:safe-set},
    if there exists a class $\mathcal{K}$ function $\alpha$ satisfying $\alpha(r)<r$ for all $r>0$ such that for every $x_k\in\mathcal X_s\subseteq \mathcal{X} \subset \mathbb{R}^n$, there exists an admissible control input $u_k\in\mathcal U$ satisfying
    \begin{align}\label{h-condition}
        \Delta h(x_k,u_k) \geq -\alpha(h(x_k)),
    \end{align}
    where $\Delta h(x_k,u_k):=h(x_{k+1})-h(x_k)$.
\end{definition}
	
	\subsection{Problem Formulation}
    Define $e_k:=x_k-x_k^*$ as the tracking error at time step $k$ where $x_k^*$ is the desired trajectory. Our objective is to seek a robust data-driven controller consisting of a nominal input $u_k^n$ for trajectory tracking and a safety correction $u_k^s$ that balances next-step tracking error $\|x_{k+1}-x_{k+1}^*\|^2$ and control intervention. 
    The corrected control command must satisfy $u_k^n + u_k^s\in \mathcal{U} \ominus \mathcal{U}^d$ and maintain the safe set ($x_k\in \mathcal{X}_s$) for all $k$ under all admissible disturbance ($\forall u_k^d\in \mathcal{U}^d$). The considered problem is formulated as:  
    \begin{subequations}\label{problem1}
        \begin{align}
        \mathbf{\mathcal{P}_1}: \quad \quad  & \mathrm{min}_{u_k^s} w_u \|u_k^s\|^2 + w_x \|x_{k+1}-x_{k+1}^*\|^2 \label{eq:objective-function}\\
        &\mathrm{s.t.}~  x_{k+1}=f(x_k) + g(x_k)u_k,  \\
        % & \quad \quad u_k = u_k^n + u_k^s + u_k^d,  \\
        & \quad \quad x_{k+1} \in \mathcal{X}_s, u_k^n + u_k^s \in \mathcal{U}\ominus \mathcal{U}^d,
        \end{align}
    \end{subequations}
    where $w_u>0$ and $w_x>0$ are weight parameters.
    
Problem $\mathcal{P}_1$ aims to balance tracking performance and safety preservation under additive disturbance. Since the functions $f(\cdot)$ and $g(\cdot)$ are unknown, problem $\mathcal{P}_1$ cannot be solved directly. 
The challenges stem from the unknown and nonlinear nature of the system model. For the unknown nonlinear system model, it is hard to exploit the input and state data to construct robust safety-critical control strategy. Furthermore, the existing robust CBF approaches typically require the disturbance-free or known system model and it is still difficult to analyze the discrete-time CBF of the unknown system under disturbance.

\section{Robust data-driven safe control}\label{secIV}
     In this section, we first construct a baseline data-driven one-step predictor where compensation filter is introduced to address disturbance impact and model mismatch. Then, we design the robust discrete-time control barrier function condition to guarantee safety based on the prediction error. Finally, we summarize the proposed robust control strategy, whose block diagram is shown in Fig.~\ref{disturbance-diagram}.

    \subsection{Data-driven One-step Predictor}
    \textbf{a) Data-driven Incremental Dynamic Model without disturbance for Nominal Controller $u_k^n$:} From the unknown system in \eqref{eq:system}, it is difficult to directly construct a prediction model since $f(\cdot)$ and $g(\cdot)$ are unavailable. To address this issue, we use the dynamic linearization technique \cite{hou2013model,hou2019model,xiong2021data} to establish a local incremental input-state model based only on the disturbance-free input-state data. We define  
    \begin{align*}
        \Delta x_{k+1}:=x_{k+1}-x_k, \quad \Delta u_{k}:=u_{k}-u_{k-1}, \\
        \Delta H_{k}:=H_{k}-H_{k-1}, \quad H_{k}=[x_k^{\mathrm{T}},u_k^{\mathrm{T}}]^{\mathrm{T}}.
    \end{align*}
    Then, under standard smoothness and generalized Lipschitz conditions, the nonlinear control-affine system in \eqref{eq:system} can be transformed into the following equivalent incremental data model form (For the detailed transformation, please refer to \cite[Theorem 3.7]{hou2013model}): 
    \begin{align}\label{eq:data-model}
        \Delta x_{k+1}=&\Phi_k \Delta H_k, \nonumber \\
        =&\phi_{x,k} \Delta x_{k} + \phi_{u,k} \Delta u_{k}.
    \end{align}
     where $\Phi_k=[\phi_{x,k},\phi_{u,k}]\in \mathbb{R}^{n\times (n+m)}$ denotes the pseudo partitioned Jacobian matrix (PPJM). The above model provides an exact incremental input–state representation of the unknown nonlinear dynamics in \eqref{eq:system}. By estimating the PPJM from measurable input–state data, this representation eliminates the need for explicit system identification or model reduction while facilitating data-driven prediction and control design.
 
    To establish the existence of $\Phi_k$ and characterize the boundedness of its estimate, we make the following assumption.
    \begin{assumption}\label{ass4}
        There exists a compact set $\mathcal{D}\subseteq \mathbb{R}^{n}\times \mathbb{R}^m$ such that, for all $(x_k,u_k) \in \mathcal{D}$, the state update map $F(x_k,u_k):=f(x_k) + g(x_k)u_k$ is continuously differentiable with respect to $u_k$, with the Jacobian given by $\frac{\partial F}{\partial u_k}(x_k,u_k)=g(x_k)$.
        The system \eqref{eq:system} satisfies the generalized Lipschitz condition, i.e., for $\|\Delta H_k\|\neq 0$,
        \begin{align}\label{eq:data-model-bound}
            \|\Delta x_{k+1}\| \leq L_x \|\Delta H_k\|,
        \end{align}
        where $L_x$ is the Lipschitz constant. Furthermore, the estimated PPJM and its input-related submatrix are assumed to be uniformly bounded, i.e., $\|\hat \Phi_k\|\leq L_x$, $\|\hat \phi_{u,k}\| \leq L_{\phi_u}$ with $0< L_{\phi_u}\leq L_x$, for $\forall k\in \mathbb{N}$.
    \end{assumption}
    Assumption \ref{ass4} is common in the implementation of  the dynamic linearization technique \cite{hou2013model}.

    With Assumption \ref{ass4} and positive parameters $\eta, \mu$, $\Phi_k$ can be estimated \cite{hou2013model} by the following update law:
    \begin{align}
        \hat \Phi_k =   \hat \Phi_{k-1} + \eta \frac{(\Delta x_k - \hat \Phi_{k-1} \Delta H_{k-1})\Delta H_{k-1}^{\mathrm{T}}}{\mu + \|\Delta H_{k-1}\|^2},
    \end{align}
    where $\eta>0$ is the learning rate and $\mu>0$ is used to avoid a zero denominator. Concretely, we have
    \begin{align}
        \hat \phi_{x,k}=\hat \phi_{x,k-1} + \eta \frac{(\Delta x_k - \hat \Phi_{k-1} \Delta H_{k-1})\Delta x_{k-1}^{\mathrm{T}}}{\mu + \|\Delta H_{k-1}\|^2}, \label{eq:phi_yk}\\
        \hat \phi_{u,k}=\hat \phi_{u,k-1} + \eta \frac{(\Delta x_k - \hat \Phi_{k-1} \Delta H_{k-1})\Delta u_{k-1}^{\mathrm{T}}}{\mu + \|\Delta H_{k-1}\|^2}. \label{eq:phi_uk}
    \end{align}
    
    To construct the nominal tracking controller, we consider the disturbance-free incremental model \eqref{eq:data-model} and define the objective function as $J(u_k^n):=\|x_{k+1}-x_{k+1}^*\|^2+\|\Delta u_k^n\|^2$ where $\Delta u_k^n:=u_k^n-u_{k-1}^n$. Substituting data model \eqref{eq:data-model} into the objective function and taking the partial derivative of $J(u_k^n)$ with respect to $u_k^n$, the nominal control law \cite{hou2013model} is derived as 
    \begin{align*}
        u_k^n=u_{k-1}^n+( I+\hat \phi_{u,k}^{\mathrm{T}}\phi_{u,k})^{-1} \hat \phi_{u,k}^{\mathrm{T}} (x_{k+1}^*-x_k-\hat \phi_{x,k} \Delta x_{k}),
    \end{align*}
    where $x_{k+1}^*$ is the desired state. To avoid calculating matrix inversion when the input dimension is large, we use a simplified controller 
    \begin{align}\label{eq:un}
        u_k^n=u_{k-1}^n+ \frac{\lambda \hat \phi_{u,k}^{\mathrm{T}} (x_{k+1}^*-x_k-\hat \phi_{x,k} \Delta x_{k})}{1+\|\hat \phi_{u,k}\|^2},
    \end{align}
    where $\lambda\in (0,1]$ is a tuning parameter.

\textbf{b) Data-driven compensation filter with disturbances:}
The incremental data model in \eqref{eq:data-model} can be considered as a one-step state predictor without disturbances. Under disturbances $u_k^d$ and original safety-filter correction $u_k^s$, the actual disturbed data-driven incremental data model becomes 
\begin{align}\label{eq:predict}
   x_{k+1} =x_k+\hat \phi_{x,k} \Delta x_{k} + \hat \phi_{u,k} (\Delta u_k^n + \Delta u_k^s + \Delta u_k^d) + w_k,
\end{align}
where $\hat \phi_{x,k}$ and $\hat \phi_{u,k}$ are the PPJM estimates updated online based on \eqref{eq:phi_yk} and \eqref{eq:phi_uk}, with $\Delta u_{k-1}$ and 
$\Delta H_{k-1}$ replaced by their commanded-input 
counterparts $\Delta u_{k-1}^c$ and $\Delta H_{k-1}^c$, respectively, where 
$\Delta u_k^c:=u_k^c-u_{k-1}^c$ and 
$\Delta H_k^c:=[\Delta x_k^{\rm T },
(\Delta u_k^c)^{\rm T }]^{\rm T }$. Consequently, the online 
estimation does not require direct measurements 
of the disturbed actuator input. In addition, $\Delta u_k^d:=u_k^d-u_{k-1}^d$ is the incremental disturbance vector and $w_k$ denotes the model error. The effect of using commanded rather than actual actuator input data on the PPJM estimation accuracy is accounted for in the model mismatch term $w_k$. The impact of disturbance $u_k^d$ on the state value $x_{k+1}$ lies in the term $\hat \phi_{u,k}\Delta u_k^d$. We define $\varsigma_k:=\hat \phi_{u,k} \Delta u_k^d$ as the disturbance impact and $d_k=\varsigma_k+w_k$ as the lumped disturbance. Inspired by data-driven disturbance-observer ideas \cite{della2020data} and residual-based fault estimation, we employ a first-order residual-driven compensation filter: 
\begin{align}\label{eq:d_k}
    \hat{d}_k=(1-\beta)\hat{d}_{k-1} + \beta r_{k}, \quad k\geq 1, \quad 0<\beta < 1,
\end{align}
where $r_{k}:=x_{k}-\hat{x}_{k|k-1}$ is the residual between the actual state $x_{k}$ and predicted state $\hat{x}_{k|k-1}$. In addition, the compensated one-step predicted state $\hat{x}_{k+1|k}$ satisfies
\begin{align}\label{eq:predict-state}
    \hat{x}_{k+1|k} = x_k+\hat \phi_{x,k} \Delta x_{k} + \hat \phi_{u,k} (\Delta u_k^n + \Delta u_k^s) + \hat{d}_k.
\end{align}

 \begin{remark}[Controller Initialization]
        To initialize the incremental predictor, the previous  state $x_{-1}$ and commanded-input components $u_{-1}^n$ and $u_{-1}^s$ are assumed to be available. At $k=0$, the controller uses the initialized predictor matrices and sets $\hat{d}_0=0$. The optimization-based controller is activated at $k=0$, while the online predictor and compensation updates start at $k=1$.
    \end{remark}
    
    \subsection{Robust Control Barrier Function}
    In this part, we first analyze the one-step predictive error.
    Then, we introduce a robust discrete-time control barrier function, which provides a tool to synthesize the controllers guaranteeing safety under bounded additive disturbance. 
    
    \textbf{a) One-step Prediction Error:} The following supporting lemma is provided to characterize the upper bound of one-step prediction error in the subsequent analysis.
  \begin{lemma}\label{lemma-d}
    Under Assumptions \ref{ass2}-\ref{ass4}, given the bounded model error $\Delta w_d^{\max}$ satisfying $\|w_k-w_{k-1}\|\leq \Delta w_d^{\max}$ for all $k\geq1$, there exists known nonnegative scalar $\Delta d^{\max} \geq 0$ such that $\|d_k-d_{k-1}\| \leq \Delta d^{\max}$ for all $k\geq1$, where 
    \begin{align*}
        \Delta d^{\max} =  2 L_{\phi_u} \Delta u_{\max}^d + \Delta w_d^{\max}.
    \end{align*}
\end{lemma}
\begin{proof}
Since $d_k=\hat \phi_{u,k}\Delta u_k^d + w_k$, it yields
\begin{align*}
    &\|d_k-d_{k-1}\|\\
    &= \|\hat \phi_{u,k}\Delta u_k^d -\hat \phi_{u,k-1}\Delta u_{k-1}^d  + w_k- w_{k-1}\|\\
    & \overset{(s.1)}{\leq} \|\hat \phi_{u,k}\Delta u_k^d -\hat \phi_{u,k-1}\Delta u_{k-1}^d\| + \| w_k- w_{k-1}\|\\
    & \overset{(s.2)}{\leq} \|\hat \phi_{u,k}\Delta u_k^d\| + \|\hat \phi_{u,k-1}\Delta u_{k-1}^d\| + \Delta w_d^{\max} \\
    & \overset{(s.3)}{\leq} 2 L_{\phi_u} \Delta u_{\max}^d + \Delta w_d^{\max},
\end{align*}
where $(s.1)$ follows the triangle inequality $\|a+b\|\leq \|a\|+\|b\|$, $(s.2)$ follows the fact that $\|w_k-w_{k-1}\|\leq \Delta w_d^{\max}$ and the triangle inequality $\|a-b\|\leq \|a\|+\|b\|$, $(s.3)$ follows the fact that $\|ab\|\leq \|a\| \|b\|$, $\|u_{k+1}^d-u_k^d\|\leq \Delta u_{\max}^d$, and $\|\hat{\phi}_{u,k}\|\leq L_{\phi_u}$ from Assumption \ref{ass4}. Thus, the proof is completed.
\end{proof}
Lemma \ref{lemma-d} bounds the variation of the additive disturbance, between consecutive time steps. Then, this bound is used to derive the following one-step prediction-error bound.

\begin{proposition}[Upper Bound of One-step Prediction Error]\label{proposition1}
    Under Assumptions \ref{ass2}-\ref{ass4} and Lemma \ref{lemma-d}, given a known upper bound $d^{\max}$ on the lumped
disturbance satisfying $\|d_k\|\leq d^{\max}$ for all
$k\geq0$, and let $\hat{d}_0=0$ and $\rho_1\geq d^{\max}$, the one-step prediction error $r_{k+1}:=x_{k+1}-\hat x_{k+1|k}$ satisfies
    \begin{align}\label{eq:tilde_d}
        \|r_{k+1}\| \leq |1-2\beta| \|r_{k}\| +\delta_d, \quad k\geq1,
    \end{align}
    where $\delta_d=\Delta d^{\max} + \beta d^{\max}$.
    Consequently, we have
    \begin{align}\label{eq:r_k}
        \|r_{k+1}\| \leq \rho_{k+1}, \quad k\geq0,
    \end{align}
    where 
    \begin{align}\label{eq:rho}
        \rho_{k+1}:=|1-2\beta|^{k} \rho_1 + \frac{1-|1-2\beta|^{k}}{1-|1-2\beta|} \delta_d.
    \end{align}
    Moreover, due to $|1-2\beta|\in [0,1)$, it can be inferred that $\lim_{k\rightarrow \infty} \sup \|r_{k+1}\| \leq \frac{\delta_d}{1-|1-2\beta|}$.
\end{proposition}

\begin{proof}
The proof can be found in Appendix \ref{proof-p1}.
\end{proof}

Proposition \ref{proposition1} quantifies how the disturbance magnitude and variation, the compensation gain $\beta$, and the initial prediction error determine the prediction-error bound. In particular, $\delta_d=\Delta d^{\max}+\beta d^{\max}$ captures the contributions of disturbance variation and magnitude without requiring the prediction error to converge to zero.

\begin{remark}
    The prediction-error bound quantifies the uncertainty between the predicted and actual next states and determines the robustness margin $\rho_{k+1}$  in the robust CBF condition. Reducing this bound can alleviate conservatism in the safety constraint but does not necessarily reduce the tracking error. In contrast, the tracking-error objective minimizes the deviation of the predicted state from the desired state. Thus, prediction-error-bound minimization and tracking-error minimization serve distinct but complementary purposes.
\end{remark}

 \textbf{b) Robust Discrete-time Control Barrier Function (R-DTCBF):} With Definition \ref{eq:definition1} in \eqref{h-condition} and Proposition \ref{proposition1}, we provide the following sufficient condition defined in \eqref{eq:resilient-CBF} to design the resilient discrete-time CBF.

\begin{definition}[Robust discrete-time CBF, relative degree one]\label{eq:definition-resilientCBF}
    The function $h:\mathbb{R}^n \rightarrow \mathbb{R}$ is called a robust discrete-time control barrier function for the disturbed system if there exists a class-$\mathcal{K}$ function $\alpha$, with $0\leq \alpha(r)\leq r$ for all $r\geq 0$, such that for every $x_k\in \mathcal{X}_s$, there exists a safety control input $u_k^s$ satisfying
    \begin{align}\label{eq:resilient-CBF}
        h(\hat{x}_{k+1|k}) -h(x_k) \geq -\alpha( h(x_k)) + L_h \rho_{k+1}.
   \end{align}
   When $\alpha(h)=\alpha h$ with $0<\alpha \leq 1$, \eqref{eq:resilient-CBF} becomes
   \begin{align}\label{eq:resilient-CBF1}
        h(\hat{x}_{k+1|k})  \geq (1-\alpha)h(x_k) + L_h \rho_{k+1}.
   \end{align}
\end{definition}

\begin{theorem}[Robust Discrete-time CBF Forward Invariance]\label{eq:theorem1}
        Consider system \eqref{eq:system} under the conditions of Proposition \ref{proposition1}. Let $x_0\in \mathcal{X}_s$ and suppose that $h$ is $L_h$-Lipschitz on $\mathcal{X}\supseteq\mathcal X_s$. Define the prediction-error ball as $\mathbb B(z,\rho):=\{x\in\mathbb R^n:\|x-z\|\leq\rho\}$ and the admissible safety-correction input set as
        \begin{align}\label{eq:K_k}
            \mathcal K_k:=&\{u_k^s\in \mathbb R^m: u_k^n+u_k^s\in\mathcal U\ominus\mathcal U^d,\mathbb B(\hat x_{k+1|k},\rho_{k+1})\subseteq\mathcal X, \nonumber \\
            &h(\hat x_{k+1|k})-h(x_k)\geq-\alpha(h(x_k))+L_h\rho_{k+1}\},
        \end{align}
        where $\hat x_{k+1|k}$ is the prediction associated with $u_k^s$ and $\rho_{k+1}$ is the prediction error bound from Proposition \ref{proposition1}. If $\mathcal K_k\neq \varnothing$ and $u_k^s\in\mathcal K_k$ is selected at every time step $k\geq0$, then the safe set $\mathcal{X}_s$ in \eqref{eq:safe-set} is forward invariant.
    \end{theorem}
	
	\begin{proof}
	    We proceed by induction. The initial condition gives $x_0\in \mathcal{X}_s$. Suppose that $x_k\in\mathcal X_s$ and we need to prove $x_{k+1} \in \mathcal{X}_s$. By Proposition \ref{proposition1} and the domain-containment condition in $\mathcal K_k$, we have $\|x_{k+1}-\hat x_{k+1|k}\|\leq\rho_{k+1}$ and $\mathbb B(\hat x_{k+1|k},\rho_{k+1})\subseteq\mathcal X$. Consequently, both $x_{k+1}$ and $\hat x_{k+1|k}$ belong to $\mathcal X$. Applying the $L_h$-Lipschitz continuity of $h(\cdot)$ on $\mathcal X$, it yields
        \begin{align*}
            h(x_{k+1})\geq& h(\hat{x}_{k+1|k})-L_h \|x_{k+1}-\hat{x}_{k+1|k}\|\\
         \geq& h(\hat{x}_{k+1|k})-L_h \rho_{k+1} 
         \geq h(x_k)-\alpha(h(x_k))\geq 0,
        \end{align*}
where the third inequality follows from \eqref{eq:resilient-CBF}, and the last follows from $h(x_k)\geq0$ and $\alpha(r)\leq r$ for all $r>0$. Together with $x_{k+1}\in\mathcal X$, this implies $x_{k+1} \in \mathcal{X}_s$. Hence, by induction, we have $x_k\in \mathcal{X}_s$ for all $k\in \mathbb{N}$.
	\end{proof}
Theorem \ref{eq:theorem1} guarantees the forward invariance of the system state provided that $u_k^s \in \mathcal K_k$ in \eqref{eq:K_k} and $\mathcal K_k\neq \varnothing$, which depends on the prediction error $\rho_{k+1}$ and the disturbance set $\mathcal{U}^d$. Meanwhile, the safety analysis relies on the prediction-error bound and does not require the residual to converge to zero.

\subsection{Robust Control Algorithm Design}
Recall original problem $\mathcal{P}_1$ in \eqref{problem1}, which aims to minimize the tracking error while maintaining the safety. R-DTCBF condition in \eqref{eq:resilient-CBF} is used to guarantee the safety. Then, under the proposed robust control strategy, problem $\mathcal{P}_1$ can be formulated as problem $\mathcal{P}_{2}$ below. 
% our goal is to find the safety correction term $u_k^s$ such that \eqref{eq:resilient-CBF} and \eqref{eq:resilientCLF} are fulfilled under the predicted state model \eqref{eq:predict-state}. The optimization problem $\mathcal{P}_{2}$ is formulated below. 
{\small{
\begin{equation}\label{eq:problem-clf-cbf}
\begin{gathered}
\hline \mathcal{P}_{2} \left(x_k, x_{k-1}, u_k^n, u_{k-1}^n, u_{k-1}^s, \hat \phi_{x, k}, \hat \phi_{u, k}, \hat{d}_k, L_h, \rho_{k+1}, x^*\right): \\
\hline \min _{u_k^s} w_u\left\|u_k^s\right\|^2+w_x \left\|\hat{x}_{k+1 \mid k}-x_{k+1}^*\right\|^2 \\
h\left(\hat{x}_{k+1 \mid k}\right)-h\left(x_k\right) \geq-\alpha\left(h\left(x_k\right)\right)+L_h \rho_{k+1} \\
\hat{x}_{k+1 \mid k}=x_k+ \hat \phi_{x, k}\left(x_k-x_{k-1}\right)+\hat \phi_{u, k}\left(u_k^n-u_{k-1}^n\right) \\
+\hat \phi_{u, k}\left(u_k^s-u_{k-1}^s\right)+\hat{d}_k, \\
\mathbb B(\hat x_{k+1|k},\rho_{k+1})\subseteq\mathcal X,\\
u_k^n+u_k^s \in \mathcal{U}\ominus \mathcal{U}^d. \\
\end{gathered}
\end{equation}}}The proposed robust data-driven safety-critical control strategy is summarized in Algorithm \ref{algo1}. Following the initialization in Remark 2, the nominal input and safety
correction are computed from $k=0$ onward. At each
subsequent sampling instant, the predictor matrices and
disturbance compensation are updated using the available
input-state data and the stored prediction. The resulting
predictor and prediction-error bound are incorporated
into problem $\mathcal{P}_2$ to determine the safety
correction.

   \begin{algorithm}[t]
	%	\small
	\caption{Robust Data-driven Discrete-time Safety-Critical Control Strategy}
	\label{algo1}
	\KwIn {{Reference trajectory; obstacle configurations; historical states and commanded inputs}; controller parameters and time horizon $T$}
	\KwOut{Safety correction $u_k^s$}
	Initialize $\hat \phi_{x,0}$, $\hat \phi_{u,0}$, $\hat{d}_{0}=0$, and $\rho_1\geq d^{\max}$; \\
    
	\For {$k=0,1,\cdots,T-1$}
	{ 

    \If { $k\geq 1$}
    {
    Compute \(r_k=x_k-\hat x_{k|k-1}\);\\
    Update the model parameters $\hat \phi_{x,k}$, $\hat \phi_{u,k}$ based on \eqref{eq:phi_yk} and \eqref{eq:phi_uk};\\
    Update the disturbance compensation term $\hat{d}_k$ in \eqref{eq:d_k}; \\
    }
    Compute the nominal control input $u_k^n$ in \eqref{eq:un} ;\\
    Compute the predicted state $\hat{x}_{k+1|k}$ in \eqref{eq:predict-state}; \\
    Update the safe control margin $\rho_{k+1}$ in \eqref{eq:rho}; \\
	  Compute $u_k^s$ by solving problem $\mathcal{P}_{2}$ in \eqref{eq:problem-clf-cbf};\\
      Store $\hat{x}_{k+1|k}$ evaluated at the selected
$u_k^s$\;
Apply $u_k^c=u_k^n+u_k^s$\;
	}
\end{algorithm}

\section{Feasibility and Stability Analysis}\label{secV}
In this section, we first investigate the feasibility of the proposed R-DTCBF constraint under bounded control inputs. Since the barrier function is evaluated at the predicted next state, the discrete-time R-DTCBF condition in \eqref{eq:resilient-CBF} is generally nonlinear in the safety correction $u_k^s$. To facilitate feasibility analysis, we derive a conservative affine sufficient condition using a first-order Taylor expansion with a bounded remainder. Based on this affine representation, we characterize its feasibility under box-constrained control inputs. Then, we establish uniform ultimate boundedness of the closed-loop tracking error by accounting for prediction errors and safety-filter interventions.

\subsection{Conservative Affine R-DTCBF and Feasibility Analysis}
Recall that the admissible safety-correction input set in Theorem \ref{eq:theorem1} is denoted by $\mathcal K_k$, which incorporates robust input admissibility, the R-DTCBF condition, and the prediction-error domain-containment condition $\mathbb B(\hat x_{k+1|k},\rho_{k+1})\subseteq\mathcal X$. To characterize the compatibility between the R-DTCBF inequality and the bounded input constraints, we define
\begin{align}\label{eq:feasibleinputset}
    \mathcal{U}_{\rm cbf}(x_k) :=\{u_k^s\in \mathcal{U}_k^s: H(x_k,u_k^s)\geq 0\},
\end{align}
where $\mathcal{U}_k^s:=\{u_k^s\in \mathbb{R}^m:u_k^n + u_k^s\in \mathcal{U} \ominus \mathcal{U}^d\}$ and
\begin{align*}
    H(x_k,u_k^s):= h(\hat{x}_{k+1|k}) -h(x_k) +\alpha( h(x_k)) - L_h \rho_{k+1}.
\end{align*}
The set $\mathcal U_{\mathrm{cbf}}(x_k)$ characterizes the admissible safety corrections satisfying the R-DTCBF inequality. In particular, the set $\mathcal K_k$ in \eqref{eq:K_k} of Theorem \ref{eq:theorem1} is obtained by additionally imposing the prediction-error domain-containment condition $\mathbb B(\hat x_{k+1|k},\rho_{k+1})\subseteq \mathcal X$. Since $H(x_k,u_k^s)$ is generally nonlinear in $u_k^s$, we then derive a conservative affine sufficient condition to facilitate feasibility analysis. 

\textbf{1) Linearized R-DTCBF Constraint:}
Since $H(x_k,u_k^s)$ is generally nonlinear in $u_k^s$, the corresponding feasible input set in $ \mathcal{U}_{cbf}(x_k)$ may not admit an affine representation. To obtain a tractable QP formulation, we use a first-order Taylor expansion of $h(\hat{x}_{k+1|k})$ around the current state $x_k$, i.e., 
\begin{align*}
    h(\hat{x}_{k+1|k}) =  h(x_{k}) + \nabla h(x_k)^{\mathrm{T}} (\hat{x}_{k+1|k}-x_k) + R_{T,k},
\end{align*}
where $R_{T,k}$ is the Taylor remainder. 
% Specifically, we assume that the Taylor remainder has an error bound, i.e., $|R_{T,k}|\leq \delta_{T,k}$ where $\delta_{T,k} \geq 0$ is an upper bound on the absolute Taylor approximation error. 
\begin{assumption}\label{ass:h}
    The barrier function $h$ is twice continuously differentiable on $\mathcal X$, and its Hessian satisfies $\|\nabla^2 h(x)\|\leq L_{\nabla h}$ for all $x\in \mathcal{X}$.
\end{assumption}
Under Assumption \ref{ass:h}, provided that the line segment connecting $x_k$ and $\hat x_{k+1|k}$ lies in $\mathcal{X}$, Taylor's theorem yields
\begin{align*}
    |R_{T,k}| \leq& \frac{L_{\nabla h}}{2} \|\hat{x}_{k+1|k}-x_k\|^2,\nonumber \\
    = & \frac{L_{\nabla h}}{2} \|c_k + \hat \phi_{u,k} u_{k}^s\|^2,
\end{align*}
where $c_k=\hat \phi_{x,k} \Delta x_{k} + \hat \phi_{u,k} \Delta u_{k}^n-\hat \phi_{u,k} u_{k-1}^s +\hat{d}_k$. Suppose the admissible input set satisfies $\underline{u}_{k}^s \leq u_{k}^s\leq \bar{u}_{k}^s$ for $\forall u_k^s\in\mathcal U_k^s$ and define $M_k=\sqrt{\sum_{i=1}^m \max \{|\underline{u}_{k,i}^s|^2, |\bar{u}_{k,i}^s|^2\}}$. By triangle inequality, we can explicitly define $\delta_{T,k}$ as a known upper bound of Taylor error $|R_{T,k}|$ satisfying
\begin{align*}
    |R_{T,k}| \leq \delta_{T,k}:=\frac{L_{\nabla h}}{2}(
\|c_k\|+\|\hat \phi_{u,k}\| M_k)^2.
\end{align*}
It follows that $R_{T,k}\geq-\delta_{T,k}$. Consequently, we have
\begin{align}\label{eq:Taylorexpansion}
    h(\hat{x}_{k+1|k}) \geq  h(x_{k}) + \nabla h(x_k)^{\mathrm{T}} (\hat{x}_{k+1|k}-x_k) - \delta_{T,k}.
\end{align}
Combining \eqref{eq:predict-state}, \eqref{eq:feasibleinputset} with \eqref{eq:Taylorexpansion}, we obtain the following conservative affine sufficient condition for the R-DTCBF inequality:
\begin{align}\label{eq:affine}
    \nabla h(x_k)^{\mathrm{T}} & (\hat \phi_{x,k} \Delta x_{k} + \hat \phi_{u,k} \Delta u_k^n + \hat \phi_{u,k} \Delta u_k^s + \hat{d}_k) \nonumber \\
    & +\alpha( h(x_k)) - L_h \rho_{k+1} -\delta_{T,k}\geq 0.
\end{align}
Since $\delta_{T,k}$ is independent of $u_k^s$, condition \eqref{eq:affine} is affine in the safety correction input where the affine form is written as:
\begin{align}\label{eq:linear}
    a(x_k)^{\rm{T}} u_k^s \leq b(x_k),
\end{align}
where $a(x_k)^{\rm{T}}=-\nabla h(x_k)^{\mathrm{T}} \hat \phi_{u,k}$ and $b(x_k)=\nabla h(x_k)^{\mathrm{T}} (\hat \phi_{x,k} \Delta x_{k} + \hat \phi_{u,k} \Delta u_k^n  + \hat{d}_k - \hat \phi_{u,k} u_{k-1}^s) +\alpha( h(x_k)) - L_h \rho_{k+1} -\delta_{T,k}$.

\textbf{2) Feasibility under Box Input Constraints:} Herein, we characterize the feasibility of the affine R-DTCBF constraint in \eqref{eq:linear} under bounded control inputs. For the robust admissible safety-correction set $\mathcal U_k^s$, we  define the componentwise bounds
\begin{align*}
   \underline u_k^s:=u_{\min}+\bar u^d-u_k^n,\qquad
\overline u_k^s:=u_{\max}-\bar u^d-u_k^n,
\end{align*}
where $\bar u^d$ denotes the componentwise disturbance bound. Thus, we have
\begin{align*}
    \mathcal U_k^s=
\{u_k^s\in\mathbb R^m:
\underline u_k^s\le u_k^s\le\overline u_k^s\}.
\end{align*}
Since the affine constraint in \eqref{eq:linear} has the form $a(x_k)^Tu_k^s\le b(x_k)$, its feasibility can be characterized by minimizing $a(x_k)^Tu_k^s$ over the nonempty set $\mathcal U_k^s$.

\begin{theorem}[Feasibility Characterization of the Affine R-DTCBF Constraint]\label{thm-feasibility}
Consider the affine constraint in \eqref{eq:linear} with the nonempty box-constrained input set $\mathcal U_k^s$. Define $a_{i}^+(x_k):=\max(a_{i}(x_k),0)$ and $a_{i}^-(x_k):=\min(a_{i}(x_k),0)$ with the $i$-th element $a_{i}(x_k)$ of the vector $a(x_k)$. For any fixed $x_k$, there exists at least one $u_k^s\in\mathcal U_k^s$ satisfying $a(x_k)^Tu_k^s\le b(x_k)$ if and only if
\begin{align}\label{eq:feasibility_condition}
    \sum_{i=1}^m
\left[
a_i^+(x_k)\underline u_{k,i}^s+
a_i^-(x_k)\overline u_{k,i}^s
\right]
\le b(x_k).
\end{align}

\end{theorem}

\begin{proof}
    For any fixed $x_k\in \mathcal X_s$, we define the feasible input set associated with the affine R-DTCBF constraint as 
    \begin{align*}
       \widetilde{\mathcal U}_{\rm cbf}(x_k) =\{u_k^s \in \mathcal U_k^s: a(x_k)^{\rm{T}} u_k^s \leq b(x_k)\}. 
    \end{align*}
    Since $\mathcal U_k^s$ is a nonempty compact box, $\widetilde{\mathcal U}_{\mathrm{cbf}}(x_k)\neq\emptyset$ if and only if 
    $\min_{u_k^s\in\mathcal U_k^s}
a(x_k)^Tu_k^s\le b(x_k)$. Because the objective is linear and the admissible set is box-constrained, its minimum is attained at a vertex of $\mathcal{U}_k^s$. In particular,
    \begin{align*}
        \min_{u_k^s\in\mathcal U_k^s} a(x_k)^{\rm{T}} u_k^s = \sum_{i=1}^{m} & [a_{i}^+(x_k) \underline u_{k,i}^s+
a_i^-(x_k)\overline u_{k,i}^s],
    \end{align*}
    Substituting the above expression into the condition $\min_{u_k^s\in\mathcal U_k^s}
a(x_k)^Tu_k^s\le b(x_k)$ establishes the necessary and sufficient condition \eqref{eq:feasibility_condition}. This completes the proof.
% Moreover, condition \eqref{eq:uniform_feasibility_condition} implies that \eqref{eq:feasibility_condition} holds for every $x\in \Omega$. Hence, we have $\widetilde{\mathcal U}_{\mathrm{cbf}}(x_k)\neq\emptyset$ for all $x\in \Omega$. This completes the proof.
\end{proof}

Theorem \ref{thm-feasibility} characterizes the feasibility of the affineR-DTCBF constraint under bounded inputs. Under Assumption \ref{ass:h} and the aforementioned line-segment condition, the affine constraint is sufficient for the original nonlinear
R-DTCBF inequality. Consequently, if an affine-feasible
correction also satisfies the line-segment and prediction-error
domain-containment conditions, then all safety requirements
defining $\mathcal{K}_k$ are fulfilled.

\begin{theorem}[Simultaneous Feasibility of Multiple Affine R-DTCBF Constraints]\label{thm-multiple_feasibility}
Consider $N_h$ affine R-DTCBF constraints $A_ku_k^s \leq b_k$ with the nonempty box-constrained input set $\mathcal{U}_k^s$ where $A_k=[a_{1,k}^{\rm T};a_{2,k}^{\rm T};\cdots;a_{N_h,k}^{\rm T}]\in \mathbb{R}^{N_h\times m}$ and $b_k=[b_{1,k};b_{2,k};\cdots;b_{N_h,k} ]\in \mathbb{R}^{N_h}$. Define the unit simplex as $\mathcal S_{N_h}:=
\left\{
\boldsymbol{\nu}\in\mathbb R_{\geq0}^{N_h}:
\mathbf 1^T\boldsymbol{\nu}=1
\right\}$. For any fixed time instant $k$, there exists at least one $u_k^s\in \mathcal{U}_k^s$ satisfying all the affine R-DTCBF constraints if and only if
{\small{\begin{align}\label{eq:multiple_feasibility}
\sum_{i=1}^{m}\big[
&(A_k^T\boldsymbol{\nu})_i^+
\underline u_{k,i}^s
+(A_k^T\boldsymbol{\nu})_i^-
\overline u_{k,i}^s
\big]
\leq\boldsymbol{\nu}^{\rm T} b_k,
\quad\forall\boldsymbol{\nu}\in\mathcal S_{N_h},
\end{align}}}
where $(\cdot)^+$ and $(\cdot)^-$ are defined as in 
Theorem~\ref{thm-feasibility}.
\end{theorem}

\begin{proof}
    The simultaneous affine R-DTCBF constraints are feasible if and only if 
    \begin{align*}
        \min_{u_k^s\in\mathcal U_k^s}
\max_{j=1,\ldots,N_h}
(a_{j,k}^{\rm T} u_k^s-b_{j,k})\leq0.
    \end{align*}
    Using the identity $\max_{j=1,\ldots,N_h}z_j=\max_{\boldsymbol{\nu}\in\mathcal S_{N_h}}\boldsymbol{\nu}^Tz$, the above condition is equivalent to 
    \begin{align*}
        \min_{u_k^s\in\mathcal U_k^s}\max_{\boldsymbol{\nu}\in\mathcal S_{N_h}}\boldsymbol{\nu}^T(A_ku_k^s-b_k)\leq0.
    \end{align*}
    Since $\mathcal U_k^s$ and $\mathcal S_{N_h}$ are 
nonempty, compact, and convex, and the objective 
function is affine in each variable separately, 
the minimax theorem yields
\begin{align*}
    \max_{\boldsymbol{\nu}\in\mathcal S_{N_h}}
    \min_{u_k^s\in\mathcal U_k^s}
    \boldsymbol{\nu}^T(A_ku_k^s-b_k)\leq 0.
\end{align*}
    Equivalently, we have 
    \begin{align*}
        \min_{u_k^s\in\mathcal U_k^s}(A_k^T\boldsymbol{\nu})^Tu_k^s
\leq\boldsymbol{\nu}^Tb_k,\quad \forall\boldsymbol{\nu}\in\mathcal S_{N_h}.
    \end{align*}
    Furthermore, applying the box-constrained linear minimization 
result in Theorem~\ref{thm-feasibility} establishes
\eqref{eq:multiple_feasibility}, completing the proof.
\end{proof}
Theorem~\ref{thm-multiple_feasibility} generalizes the feasibility characterization in Theorem \ref{thm-feasibility} to multiple simultaneous affine R-DTCBF constraints. In particular, when $N_h=1$, Theorem~\ref{thm-multiple_feasibility} reduces to the feasibility condition in \eqref{eq:feasibility_condition}. Different from individual feasibility characterization, Theorem~\ref{thm-multiple_feasibility} explicitly accounts for potential conflicts among multiple safety constraints under bounded control inputs. Based on this characterization, we next investigate the maximum prediction uncertainty that can be accommodated without compromising the feasibility of the affine safety constraints.

 Recall the single affine R-DTCBF condition in \eqref{eq:affine}. For multiple safety constraints, we define $a_{j,k}^{\rm T}=-\nabla h_j(x_k)^{\rm T}\hat\phi_{u,k}$ and $b_{j,k}^0={}
\nabla h_j(x_k)^{\rm T} c_k+\alpha_j(h_j(x_k))-\delta_{T,j,k}$. Then, we have $a_{j,k}^{\rm T} u_k^s\leq b_{j,k}^0-L_{h_j}\rho_{k+1}$. Define $b_k^0=[b_{1,k}^0;b_{2,k}^0;\cdots;b_{N_h,k}^0]$ and $l=[L_{h_1};L_{h_2};\cdots;L_{h_{N_h}}]$. The multiple affine R-DTCBF constraints can be compactly expressed as 
\begin{align}\label{eq:prediction-affine}
A_ku_k^s+\ell\rho_{k+1}\leq b_k^0,
\end{align}
which explicitly separates the prediction uncertainty from the other quantities affecting feasibility.

\begin{corollary}[Maximum Admissible Prediction Uncertainty]\label{corollary-prediction}
Consider the multiple affine R-DTCBF constraints in \eqref{eq:prediction-affine} with the nonempty box-constrained input set $\mathcal U_k^s$ and positive Lipschitz bounds $L_{h_j}>0$, for all $j=1,\ldots,N_h$. Define the critical prediction uncertainty as
\begin{align}\label{eq:rho_crit}
    \rho_k^{\mathrm{crit}}:=
\max_{u_k^s\in\mathcal U_k^s}
\min_{j=1,\ldots,N_h}
\frac{b_{j,k}^0-a_{j,k}^Tu_k^s}
{L_{h_j}}.
\end{align}
For any given prediction-error bound $\rho_{k+1}\geq0$, the multiple affine R-DTCBF constraints are simultaneously feasible if and only if $\rho_{k+1}\leq \rho_k^{\mathrm{crit}}$.
\end{corollary}

\begin{proof}
   The simultaneous affine R-DTCBF constraints are feasible if and only if there exists $u_k^s\in\mathcal U_k^s$ such that $a_{j,k}^Tu_k^s\leq b_{j,k}^0-L_{h_j}\rho_{k+1}$, for all $j=1,2,\ldots,N_h$. Since $L_{h_j}> 0$, the above inequalities are equivalent to 
   \begin{align*}
       \rho_{k+1}\leq\frac{b_{j,k}^0-a_{j,k}^Tu_k^s}{L_{h_j}},\qquad\forall j.
   \end{align*}
   Therefore, we have
   \begin{align*}
       \rho_{k+1}\leq \min_{j=1,\ldots,N_h} \frac{b_{j,k}^0-a_{j,k}^Tu_k^s} {L_{h_j}}.
   \end{align*}
   Since the minimum of finitely many affine functions is continuous and $\mathcal U_k^s$ is nonempty and compact, the maximum in \eqref{eq:rho_crit} is attained. Thus, a feasible safety correction exists if and only if $\rho_{k+1}\leq \rho_k^{\mathrm{crit}}$.
\end{proof}

For practical implementation, the max--min problem 
in \eqref{eq:rho_crit} can be equivalently formulated 
as the following linear program by introducing an 
auxiliary scalar variable $\sigma\in\mathbb{R}$:
\begin{align}
\label{eq:critical_uncertainty_lp}
    \max_{u_k^s,\sigma}\quad & \sigma \\
    \mathrm{s.t.}\quad 
    & A_ku_k^s+\ell\sigma\leq b_k^0, \nonumber\\
    & \underline u_k^s\leq u_k^s
    \leq\overline u_k^s. \nonumber
\end{align}
The optimal objective value satisfies 
$\sigma^\star=\rho_k^{\mathrm{crit}}$, which enables 
efficient computation of the maximum admissible 
prediction uncertainty. A negative value of $\rho_k^{\mathrm{crit}}$ indicates that the affine safety constraints are infeasible even in the absence of prediction uncertainty.

Combining Proposition \ref{proposition1} and Corollary \ref{corollary-prediction} reveals an explicit relationship between prediction uncertainty and the feasibility of the affine R-DTCBF constraints. In particular, Proposition \ref{proposition1} characterizes the prediction uncertainty induced by actuator-side disturbance, model mismatch, and the compensation-filter parameters, whereas Corollary \ref{corollary-prediction} characterizes the maximum prediction uncertainty that can be accommodated by the available control authority. Accordingly, we define the feasibility margin as $\mathcal F_k:=\rho_k^{\mathrm{crit}}-\rho_{k+1}$. The multiple affine R-DTCBF constraints are simultaneously feasible if and only if $\mathcal F_k\geq0$. This characterization reveals that an excessively conservative prediction-error bound may compromise feasibility despite imposing a more stringent safety condition.

\subsection{Uniform Ultimate Boundedness of the Tracking Error}
In this part, we analyze the closed-loop tracking performance of the proposed method. Existing results on model-free adaptive control have established tracking convergence and bounded-input and bounded-output stability under suitable conditions using contraction-mapping method \cite{hou2019model}. However, incorporating a robust safety filter into the nominal controller introduces additional control interventions that may compromise nominal tracking performance. Moreover, under additive disturbances and model mismatch, the data-driven prediction error need not vanish. Motivated by these challenges, we characterize the closed-loop tracking performance by explicitly accounting for prediction uncertainty, nominal tracking imperfections, and safety-correction variations. The resulting bound reveals how these factors jointly affect the transient and ultimate tracking performance.

	Let $e_k=x_k-x_k^*$ denote the tracking error. Define the nominal compensated one-step predictor as
\begin{align*}
    \hat{x}_{k+1|k}^n:= x_k + \hat \phi_{x,k} \Delta x_{k} + \hat \phi_{u,k} \Delta u_k^n  + \hat{d}_k,
\end{align*}
and the corresponding nominal predicted tracking error as
\begin{align}\label{eq:nominalerror}
    \hat{e}_{k+1|k}^n := \hat{x}_{k+1|k}^n -x_{k+1}^*.
\end{align}
Motivated by the nominal stability results of model-free adaptive control, we consider the following contraction condition.

\begin{assumption}[Nominal Tracking Contraction]\label{ass:nominal}
Under the nominal controller \eqref{eq:un}, there exists a positive definite matrix $P=P^{\rm T} \succ 0$, a constant $c_3 \in (0,\lambda_{\max}(P))$, and a uniformly bounded nonnegative sequence $\Delta_k^n\le\bar\Delta^n$ such that 
        \begin{align}\label{eq:resilientCLF}
        % c_1\|e_k\|^2 \leq& V(e_k) \leq c_2 \|e_k\|^2, \nonumber \\
            V(\hat{e}_{k+1|k}^n) -V(e_k) \leq&  - c_3 \|e_k\|^2+\Delta_k^n,
        \end{align}
        where $V(e)=e^{\mathrm{T}}Pe$.
\end{assumption}
Assumption \ref{ass:nominal} characterizes practical contraction of the nominal compensated tracking error, with $\Delta_k^n$ accounting for bounded nominal prediction and compensation imperfections. We next establish the boundedness of the actual tracking error under prediction uncertainty and safety-filter interventions.

    \begin{theorem}[Uniform Ultimate Boundedness of the Tracking Error]\label{eq:theorem2}
        Consider system \eqref{eq:system} under the conditions of Proposition \ref{proposition1} and Assumption \ref{ass:nominal}. Suppose that, at every time step, the R-DTCBF safety filter admits a correction satisfying $u_k^s\in\mathcal K_k$ in Theorem 1. Furthermore, assume that the safety-correction variation is uniformly bounded, i.e., $\|\Delta u_k^s\|\le\overline{\Delta u^s}$ for all $k\geq0$, where $\Delta u_k^s:=u_k^s-u_{k-1}^s$. Define 
        \begin{align*}
    \bar\rho := \sup_{k\ge 1}\rho_{k}
=\max\left\{\rho_1,\frac{\Delta d^{\max} + \beta d^{\max}}{1-|1-2\beta|}\right\}.
\end{align*}
        Then, the closed-loop tracking error $e_k$ is uniformly ultimately bounded (UUB). Specifically, for any $\varepsilon>0$ satisfying $\gamma := (1+\varepsilon)\Bigr(1-\frac{c_3}{c_2}\Bigl) \in (0,1)$, the following inequality holds: 
\begin{align}\label{eq:error-bound}
    \|e_k\|^2 \leq& \frac{c_2}{c_1}\gamma^k \|e_0\|^2 +\frac{\left(1+\frac{1}{\varepsilon}\right)c_2}{c_1(1-\gamma)}\,(L_{\phi_u} \overline{\Delta u^s} +\bar\rho)^2 \nonumber \\
    &+ \frac{1+\varepsilon}{c_1(1-\gamma)}\overline{\Delta^n},
\end{align} 
where $c_1:=\lambda_{\min}(P)$, $c_2:=\lambda_{\max}(P)$, and $\overline{\Delta^n} := \sup_{k \geq 0} \Delta_k^n$.
\end{theorem}

    \begin{proof}
        The proof can be found in Appendix \ref{proof-th2}.
    \end{proof}
Theorem \ref{eq:theorem2} quantifies the effects of 
prediction uncertainty and safety-filter interventions 
on closed-loop tracking performance. Different from the conventional dynamic-linearization-based model-free adaptive control \cite{hou2019model}, the proposed framework explicitly 
accounts for the impact of robust safety enforcement on 
tracking stability. The ultimate bound depends on the 
nominal tracking imperfection $\overline{\Delta^n}$, 
the prediction-error bound $\bar{\rho}$, and the 
safety-correction variation $\overline{\Delta u^s}$. 
Notably, the direct contribution of the safety filter 
depends on the variation of the safety correction rather 
than its absolute magnitude, suggesting that smoother 
safety interventions can improve the guaranteed tracking 
performance. In the absence of safety corrections, the 
bound reduces to a practical tracking guarantee under 
prediction uncertainty and nominal tracking imperfections, 
provided that the remaining tracking assumptions hold. 
When all three perturbation terms are identically zero, 
exponential tracking-error convergence is recovered. 
Nevertheless, removing the safety filter generally 
sacrifices the guarantee of forward invariance of the safe set.
 
\section{Simulation Results}\label{secVI}
  In this section, we validate the proposed method using a six-joint robotic arm mounted on a mobile robot simulated in physics-based Gazebo environment, whose gravity, friction, actuator lag, and low-level joint controllers are all unknown to the controller.

\subsection{Simulation Setup}\label{sec:sim-setup}

\subsubsection{Platforms and tasks}
\begin{figure}[t]
    \centering
    \includegraphics[width=0.48\textwidth]{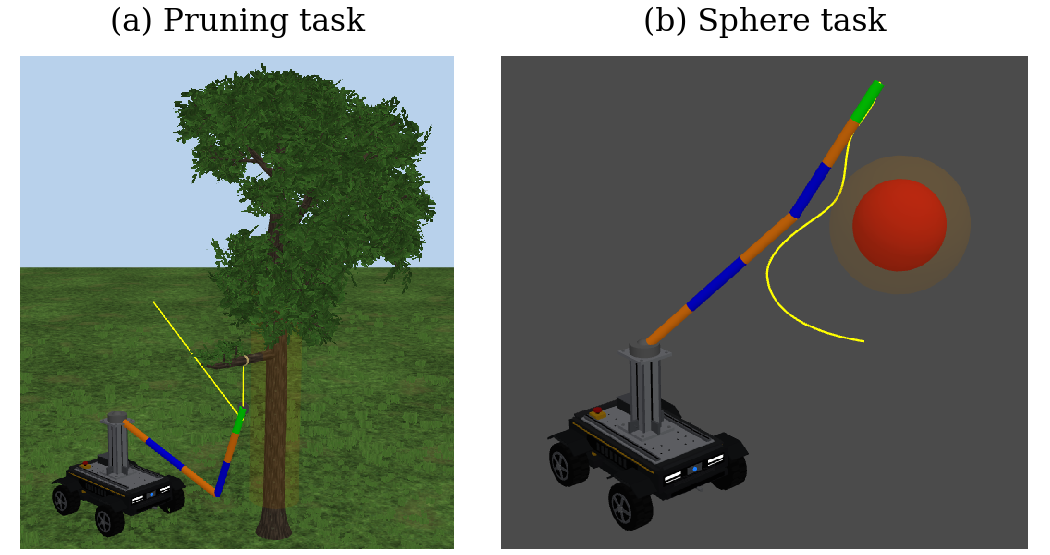}
    \caption{The two Gazebo tasks; the yellow line is the reference path. (a) Pruning: reach the cutting point under the branch without hitting the trunk. (b) Sphere: follow the path around the red sphere (the shaded shell is the safety distance).}
    \label{fig:gz-scene}
    \vspace*{-10pt}
\end{figure}

We evaluate the proposed controller and the baseline on a six-joint manipulator in Gazebo (Fig.~\ref{fig:gz-scene}). Table~\ref{tab:simsetup} summarizes the simulation parameters. At sampling instant $k$, the high-level control state is the vector of joint angles, $x_k=q_k\in\mathbb{R}^6$, and the input $u_k^c\in\mathbb{R}^6$ is the vector of commanded joint velocities (rad/s) generated by the high-level controller, whereas $u_k=u_k^c+u_k^d$ denotes the input after disturbance injection. At this interface, we model the joint-angle evolution as $q_{k+1}=f(q_k)+g(q_k)u_k$ where functions $f(\cdot)$ and $g(\cdot)$ are unknown to both controllers.
\begin{itemize}
    \item \textbf{Low-level joint control:} Both high-level controllers send velocity commands to Gazebo through ROS2 and use the same low-level joint controllers. Joints~1 and~2 use proportional–integral (PI) velocity control. For each joint $j\in\{1,2\}$, we set the proportional gain to $k_{p,j}=\omega_c I_{j,\max}$, where $I_{j,\max}$ is the maximum effective inertia of joint~$j$ along the reference trajectory. A target bandwidth of $\omega_c=60~\mathrm{rad/s}$ gives $k_{p,1}=77$ and $k_{p,2}=116$. We set $k_{i,j}=10k_{p,j}$ to reduce steady-state velocity errors due to gravity. We selected these gains independently of the performance of either high-level controller. Joints~3--6 use Gazebo's built-in Open Dynamics Engine (ODE) velocity motors because their lower effective inertias make explicit PI torque control more sensitive to gain selection and more susceptible to numerical instability. The simulation includes gravity, joint damping, friction, and torque limits, so the actual joint velocities can differ from the commanded values. The low-level gains and physical plant parameters are unknown to both high-level controllers.
    \item \textbf{Evaluation tasks:} We evaluate both controllers on the two tasks shown in Fig.~\ref{fig:gz-scene}. In the \emph{pruning} task, the end effector approaches a cutting point beneath a branch while avoiding contact with the tree trunk. The simulator releases the branch when the end effector comes within $1~\mathrm{cm}$ of the cutting point. In the \emph{sphere} task, the end effector tracks a reference path that dips toward a spherical obstacle while maintaining clearance from its surface.
\end{itemize}

\begin{table}[t]
\centering
\caption{Simulation parameter settings}
\label{tab:simsetup}
\small
\begin{tabular}{lc}
\toprule
& Gazebo arm (pruning / sphere)\\
\midrule
Joints & 6 \\
Sampling time $\mathrm{d}t$  & 0.05\,s \\
Horizon $T$ & 300 steps (15\,s)\\
Input limit & $|u_i|\le 1.15$\,rad/s\\
Obstacle & Tree trunk / sphere \\ 
Safety distance $d_s$ & 0.14\,m / 0.24\,m\\
Disturbance bound $u^d_{\max}$ & 0.19 / 0.14\,rad/s\\
Prediction-error bound $\bar \rho$ & 0.03125 / 0.025\,rad\\
$\lambda$, $w_u$, $w_x$, $L_{\phi_u}$ & 1, 0.002, 35,  0.05\\
Lumped disturbance bound $d^{\max}$ & 0.0145 / 0.012\,rad\\
$\eta$, $\mu$, $\beta$, $\alpha$, $\Delta w^{\max}$ & 0.12, $10^{-3}$, 0.5, 0.95, 0.005\,rad\\
% \multicolumn{2}{l}{Common: $\eta=0.12$, $\mu=10^{-3}$, $\beta=0.5$, $\alpha=0.95$, $\Delta w^{\max}_d=0.005$}\\
\bottomrule
\end{tabular}
\end{table}

\subsubsection{Disturbance design} The disturbance pushes the arm toward the obstacle, $u^d_k=-\frac{\nabla h(q_0)}{\|\nabla h(q_0)\|}\theta_k$, with $\theta_k=0$ for $k<60$, $\theta_k=\theta$ for $60\le k\le180$, and $\theta_k=0$ afterwards. The magnitude $\theta$ is piecewise constant and bounded, so Assumption~\ref{ass3} holds with $u_{\max}^d=\theta$. Parameters $\hat \phi_{x,0}$ and $\hat \phi_{u,0}$ are set as the unit matrix $\rm{I_6}$ and $\rm{d} t* I_6$, respectively. In Gazebo, the disturbance bound $u^d_{\max}$ is the magnitude the controller is built for Table~\ref{tab:simsetup}, and $\rho_k$ follows Proposition~\ref{proposition1} with that bound. 

\subsubsection{Performance metrics}
 We use the root mean square error (RMSE), defined as $\mathrm{RMSE} = \sqrt{\frac{1}{T} \sum_{k=1}^{T} \|p_k - p_k^*\|_2^2}$, to evaluate the tracking error, where $p_k^*$ is the desired end-effector task-space trajectory. The position of the end-effector in the workspace is obtained through the forward-kinematic mapping $p_k=p(q_k)$. Safety constraints include the limitations of the state $q_k$ and input $u_k$, and the external obstacle.
In Gazebo, safety is checked at 12 points along the arm (the middle and the end of every link). Each point $m$ has its own barrier function $h_m(q_k)$, the squared distance to the obstacle minus $d_s^2$, and its own R-DTCBF constraint. A state is safe if $h_m(q_k)\ge 0$ for all $m$. Safety is measured by the smallest barrier value $\min_{k,m}h_m(q_k)$ and the number of unsafe steps. Under the selected simulation parameters, the admissible safety-correction input set in \eqref{eq:K_k} remains nonempty throughout the simulations, ensuring the existence of a feasible control input at each sampling instant $k$. 

\subsubsection{Compared methods}
\begin{itemize}
\item \textbf{The proposed controller:} We implement Algorithm \ref{algo1} using the conservative affine R-DTCBF constraints in \eqref{eq:linear} for all 12 collision-avoidance points. The resulting quadratic program minimizes the predicted tracking error and safety-filter intervention while respecting the robust input constraints and state-domain containment condition.
\item \textbf{Baseline (standard CBF-QP):} A standard CBF-QP assuming $q_{k+1}=q_k+\mathrm{d}t\,u_k$, with nominal input $u^n_k=(q^*_{k+1}-q^*_k)/dt+K(q^*_k-q_k)$, where  $K\in\mathbb{R}^{6\times 6}$ is a diagonal gain matrix, and a standard discrete-time CBF constraint at each of the 12 points under the same joint and input limits. It has no data-driven predictor, no compensation filter $\hat{d}_k$, and no robust margin $\rho_k$. The gain $K=20I_6\,\mathrm{s}^{-1}$ (the same gain of $20~\mathrm{s}^{-1}$ on every joint) was tuned on the disturbance-free sphere task only and then fixed.
\end{itemize}
The proposed controller and the baseline use the same robotic arm, start pose, reference, obstacle, and disturbance.

\subsection{Numerical Validation of Theoretical Results}

\begin{figure}[t]
    \centering
    \includegraphics[width=0.45\textwidth]{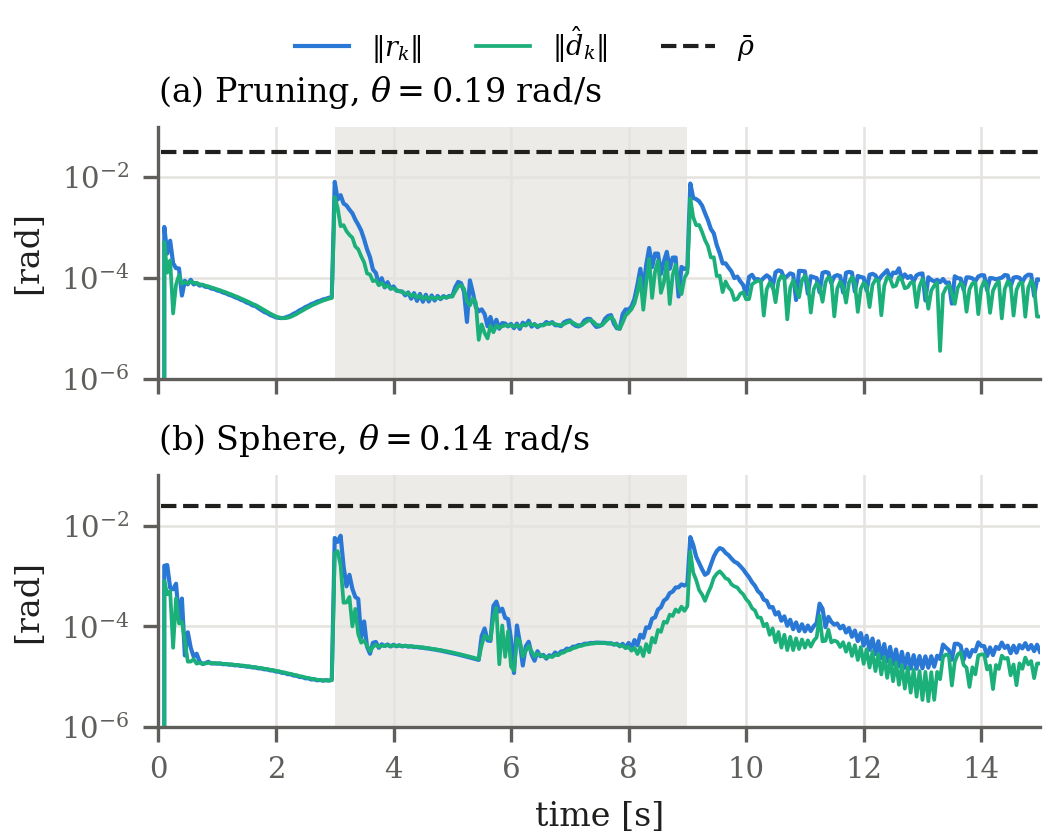}
    \caption{Prediction error $\|r_k\|$, compensation $\|\hat{d}_k\|$, and bound $\bar{\rho}$ of the proposed controller at the design bound. (a) Pruning (b) Sphere.}
    \label{fig:gz-residual}
    \vspace*{-10pt}
\end{figure}

\paragraph{Prediction error bound, safety and feasibility guarantee}
Fig.~\ref{fig:gz-residual} compares the prediction error $\|r_k\|$ with the robust margin bound $\bar{\rho}$ from Proposition~\ref{proposition1} and Theorem~\ref{eq:theorem2}, and shows the compensation $\|\hat{d}_k\|$ in \eqref{eq:d_k}. The residual (prediction error) peaks when the disturbance starts and stops, but never exceeds the bound, and the QP remains feasible at every sampling instant. These results provide numerical evidence of the validity of the prediction-error bound and the feasibility of the implemented R-DTCBF constraints, consistent with the observed closed-loop safety.

\begin{figure}[t]
    \centering
    \includegraphics[width=0.45\textwidth]{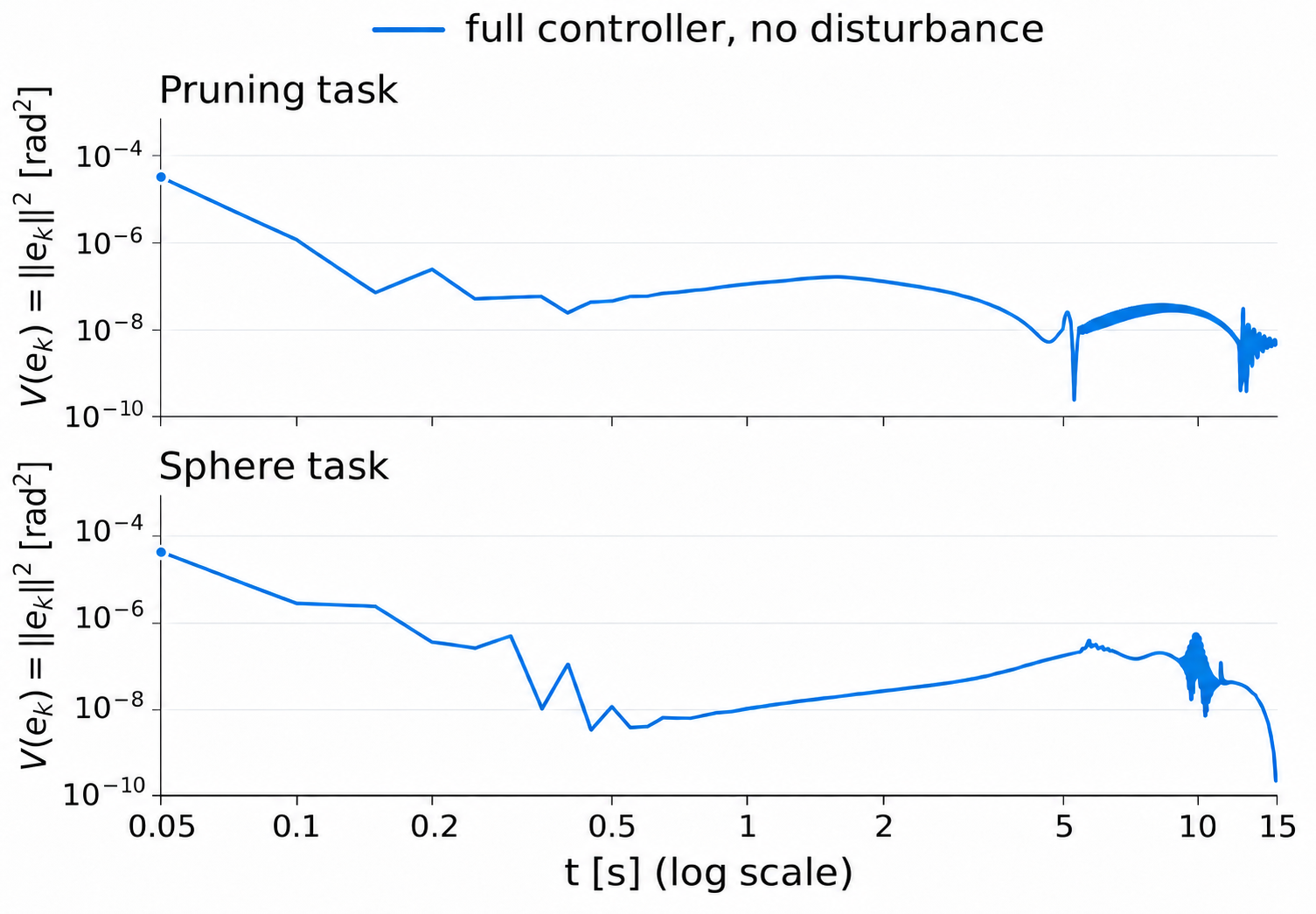}
    \caption{Lyapunov function $V(e_k)$ without disturbance.}
    \label{fig:gz-lyapunov}
    \vspace*{-10pt}
\end{figure}

\paragraph{Nominal tracking contraction (Assumption~5)} To access the nominal practical tracking property in Assumption \ref{ass:nominal}, we collected samples of $e_k$ and $\hat{e}_{k+1|k}^n$ along nominal trajectories. For all collected samples, the practical Lyapunov contraction condition $V(\hat{e}_{k+1|k}^{n})\leq
(1-c_3)V(e_k)+\bar{\Delta}^{n}$ is satisfied with $P=I$, $c_3=0.9\in(0,1)$, and
$\bar{\Delta}^{n}=2.35\times10^{-5}$, providing numerical evidence supporting Assumption~ \ref{ass:nominal} along the tested trajectories, which further supports Theorem \ref{eq:theorem2}. In addition, Fig.~\ref{fig:gz-lyapunov} illustrates the evolution of the Lyapunov function $V(e_k)$ in the absence of disturbances. The value of $V(e_k)$ remains well below 
$10^{-4}$, indicating high tracking accuracy of the nominal controller without disturbance.

\subsection{Results under Additive Disturbance}\label{sec:sim-gazebo}

\begin{figure*}[t]
    \centering
    \includegraphics[width=0.95\textwidth]{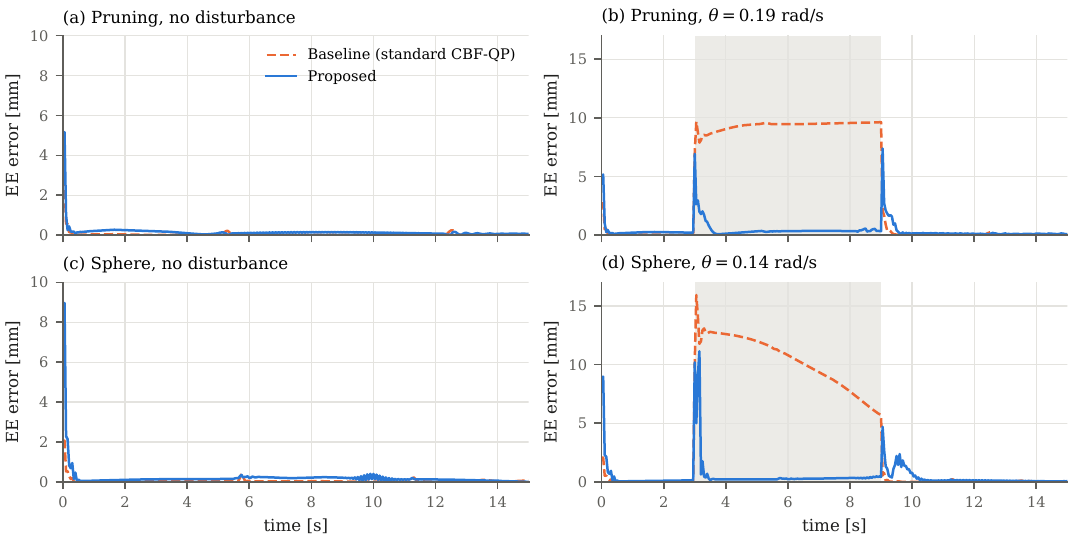}
    \caption{End-effector tracking error in Gazebo. (a) Pruning, no disturbance (b) Pruning, $\theta=0.19~\rm{rad/s}$ (c) Sphere, no disturbance (d) Sphere, $\theta=0.14~\rm{rad/s}$. The shaded interval is when the disturbance acts.}
    \label{fig:gz-ee}
    \vspace*{-10pt}
\end{figure*}

\paragraph{Tracking error}
To evaluate the tracking performance of both controllers, the pruning and sphere tasks are performed with and without external disturbances. Both controllers follow the same reference trajectory and are evaluated under the same disturbance conditions. The disturbance is directed toward the obstacle. The tracking error is calculated using RMSE. As shown in Fig.~\ref{fig:gz-ee}, without disturbance, the baseline is slightly more accurate (RMSE of $0.2~\rm{mm}$ versus $0.4$--$0.8~\rm{mm}$), mainly because the initial joint offset was larger in the proposed controller's runs. After the first second, the RMSE is $0.14$--$0.16~\rm{mm}$ for the proposed controller and $0.04$--$0.05~\rm{mm}$ for the baseline. Under the disturbance, the proposed controller reduces the RMSE from $5.93$ to $0.88\,\rm{mm}$ in the pruning task and from $6.69$ to $1.39\,\rm{mm}$ in the sphere task. The baseline needs a nonzero error for its proportional correction to oppose a constant disturbance, so it stays about $9.4~\rm{mm}$ off the path in pruning and $6$--$13~\rm{mm}$ off in the sphere task, and its error grows roughly in proportion to the disturbance magnitude $\theta$ (Table~\ref{tab:gz-results}). In contrast, the proposed controller peaks briefly when the disturbance starts ($6.9~\rm{mm}$ in pruning, $11.1~\rm{mm}$ in sphere) and stops ($7.4~\rm{mm}$ in pruning), while the compensation filter converges (Fig.~\ref{fig:gz-ee}). It returns below $1~\rm{mm}$ within $0.45~\rm{s}$
and $0.3~\rm{s}$, respectively, and stays there while the disturbance acts.

\begin{table}[t]
\caption{End-effector error in Gazebo, RMSE / max [mm]}
\label{tab:gz-results}
\vspace{-15pt}
\begin{center}
\begin{threeparttable}
\begin{tabular}{l c c c}
\specialrule{0.15em}{3pt}{3pt}
\textbf{Task} & \textbf{$\theta$ [rad/s]} & \textbf{Proposed} & \textbf{Baseline (standard CBF-QP)} \\
\specialrule{0.05em}{3pt}{3pt}
Pruning & $0$ & 0.44 / 5.2$^{\rm a}$ & 0.23 / 2.8$^{\rm a}$ \\
 & $0.063$ & 0.51 / 5.2$^{\rm a}$ & 1.98 / 3.3 \\
 & $0.127$ & 0.67 / 5.2$^{\rm a}$ & 3.96 / 6.4 \\
 & $0.19$ (design) & \textbf{0.88} / 7.4 & 5.93 / 9.7 \\
 & $0.30^\dagger$ & 3.58 / 16.7 & 9.36 / 15.3 \\
 & $0.317^\dagger$ & 3.97 / 18.3 & 9.89 / 16.2 \\
\specialrule{0.05em}{3pt}{3pt}
Sphere & $0$ & 0.77 / 9.0$^{\rm a}$ & 0.18 / 2.1$^{\rm a}$ \\
 & $0.14$ (design) & \textbf{1.39} / 11.1 & 6.69 / 15.9 \\
\specialrule{0.15em}{3pt}{3pt}
\end{tabular}
\begin{tablenotes}[flushleft]
\scriptsize
\item[a] The maximum occurs at the first step and comes from a small initial joint offset left by the simulator. Without disturbance, the maxima of the two controllers after the first second differ by less than $0.03~\rm{mm}$. $^\dagger$ Above the disturbance upper bound, Assumption~\ref{ass3} does not hold and the tracking error increases sharply.
\item[] All runs: no unsafe step and no infeasible QP.
\end{tablenotes}
\end{threeparttable}
\end{center}
\vspace{-10pt}
\end{table}

\paragraph{Safety margin}

\begin{figure}[t]
    \centering
    \includegraphics[width=0.95\columnwidth]{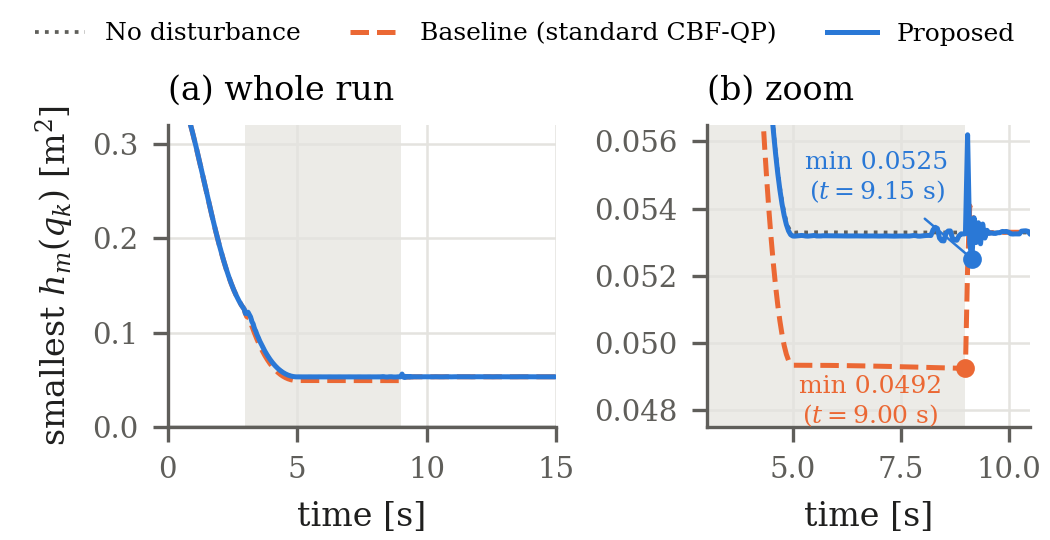}
    \caption{Smallest barrier value $h_m(q_k)$ in the pruning task at
$\theta=0.19~\rm{rad/s}$ (larger is farther from the trunk). (a) Whole run.
(b) Zoom on the disturbance window, with each controller's minimum marked.}
    \label{fig:gz-hm}
    \vspace*{-10pt}
\end{figure}

Both controllers remain safe in every run. In the pruning task, Fig.~\ref{fig:gz-hm} shows that the proposed controller keeps the arm farther from the trunk, with a
smallest barrier value of $0.0525$ against $0.0492$ for the baseline.

% ---------------------------------------------------------------------
\subsection{Robustness Evaluation}\label{sec:sim-robust}
In this part, we test the robustness of the proposed controller to the disturbance of varying magnitude, actuator degradation, and unexpected payload changes.

\begin{figure}[t]
    \centering
    \includegraphics[width=0.45\textwidth]{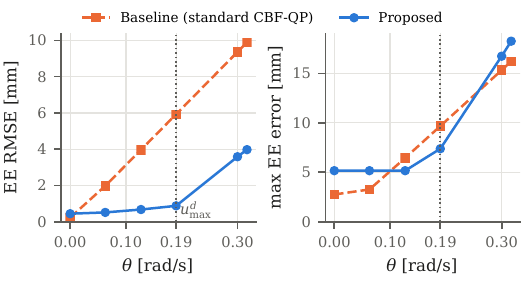}
    \caption{Effect of the disturbance magnitude $\theta$ in the pruning task. Left: RMSE. Right: maximum error. The dotted line marks the design bound.}
    \label{fig:gz-sweep}
    \vspace*{-10pt}
\end{figure}

\paragraph{Sensitivity to disturbance magnitude}
The proposed controller is designed for a disturbance magnitude bound of $u_{max}^d=0.19\,\rm rad/s$. To evaluate its robustness to different disturbance levels, the actual disturbance magnitude $\theta$ is varied over $\{0.063,0.127,0.19,0.30,0.317\} ~\rm rad/s$. As shown in Fig.~\ref{fig:gz-sweep}, the baseline error
grows roughly in proportion to $\theta$, whereas the RMSE of the proposed controller stays below $0.9\,\rm mm$ up to the disturbance bound, which is $4$ to $7$ times lower. Above the disturbance bound, Assumption~\ref{ass3} no longer holds and the RMSE of the proposed controller rises
to about $4\,\rm mm$, still $2.5$ times lower than the baseline. Its maximum
tracking error, however, becomes slightly larger than the baseline's because of the peak
when the disturbance stops. In all cases, the prediction error stays within $\bar \rho$ and the arm remains safe.

\begin{figure*}[t]
    \centering
    \includegraphics[width=0.95\textwidth]{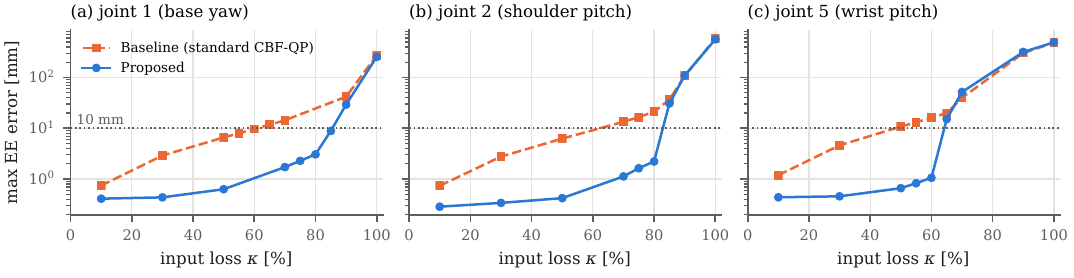}
    \caption{Actuator degradation in the sphere task: maximum end-effector error after the loss versus the fraction of input lost $\kappa$ on one joint. (a) Joint 1 (b) Joint 2 (c) Joint 5. The dotted line is the $10~\rm{mm}$ threshold.}
    \label{fig:gz-degrade}
    \vspace*{-10pt}
\end{figure*}

\paragraph{Sensitivity to actuator degradation}
We consider another scenario where the motor loses part of its strength, which is regarded as the common actuator-side disturbance.
In the sphere task without other disturbance, one joint delivers only the
fraction $(1-\kappa)$ of its commanded velocity from $t=6~\rm{s}$ on (ramped in
over $1~\rm{s}$), i.e., $u_k^d=-\kappa\,(u_k^n+u_k^s)$ on that joint, which is
unknown to the controller. We test joints 1, 2, and 5, which move along this
path, and count tracking as held while the maximum error after the loss stays
below $10~\rm{mm}$. Table~\ref{tab:gz-degrade} and Fig.~\ref{fig:gz-degrade} show that the proposed controller holds tracking at much larger losses than the baseline. For losses of
$30\%$ or more, up to its limit, its RMSE is $5$ to $22$ times smaller. For
example, with half of joint 5's input lost, it is $0.37~\rm{mm}$ against
$5.47~\rm{mm}$. This is because the online update~\eqref{eq:phi_uk} adapts the
predictor to the reduced input effectiveness, whereas the baseline relies on
proportional feedback. The proposed controller loses tracking only when the
raised command reaches the input limit, i.e., when the motor no longer has
enough strength left. At $90$--$100~\%$ loss, both controllers lose tracking. These losses far exceed the tolerable disturbance bound: where tracking still holds, $\|u_k^d\|$ is $4$ to $6$ times the tolerable bound, so Assumption~\ref{ass3} is
violated. Even so, the prediction error stays within $\bar \rho$, none of the runs had an unsafe step or
an infeasible QP. The closest approach to the safety distance was $60~\rm{mm}$
for the proposed controller and $8~\rm{mm}$ for the baseline.

\begin{table}[t]
\caption{Largest input loss $\kappa$ at which tracking performance is maintained (max error $\leq 10~\rm{mm}$)}
\label{tab:gz-degrade}
\vspace{-15pt}
\begin{center}
\begin{tabular}{l c c}
\specialrule{0.15em}{3pt}{3pt}
\textbf{Degraded joint} & \textbf{Proposed} & \textbf{Baseline} \\
\specialrule{0.05em}{3pt}{3pt}
Joint 1 (base) & $85~\%$ & $60~\%$ \\
Joint 2 (shoulder) & $80~\%$ & $50~\%$ \\
Joint 5 (wrist) & $60~\%$ & $30~\%$ \\
\specialrule{0.15em}{3pt}{3pt}
\end{tabular}
\end{center}
\vspace{-10pt}
\end{table}

\begin{figure*}[t]
    \centering
    \includegraphics[width=0.95\textwidth]{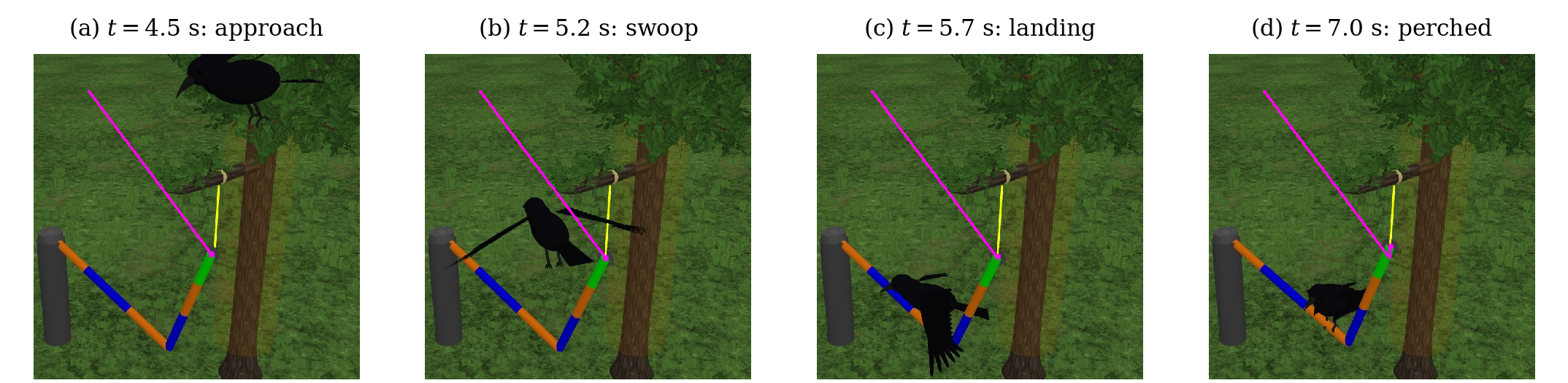}
    \caption{Payload test in the pruning task: a bird flies from the tree and lands on link 3, adding a $1~\rm{kg}$ load at $t=6~\rm{s}$. The magenta line is the end-effector path so far and the yellow line the reference. The frames are from the baseline run; the proposed controller's run looks the same, since the two arm poses differ by less than $2~\rm{mm}$.}
    \label{fig:gz-payload-frames}
    \vspace*{-10pt}
\end{figure*}

\begin{figure}[t]
    \centering
    \includegraphics[width=0.45\textwidth]{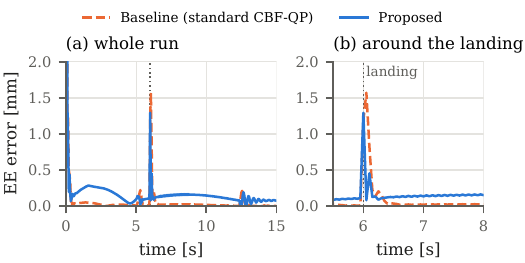}
    \caption{End-effector error in the payload test. (a) Whole run; the initial offset at $t=0$ (up to $5~\rm{mm}$) is cut off. (b) Around the landing at $t=6~\rm{s}$ (dotted line).}
    \label{fig:gz-payload-error}
    \vspace*{-10pt}
\end{figure}

\paragraph{Sensitivity to payload change}
In this case, we consider that the payload of the arm itself changes during the runs. For example, a bird lands on the arm link and adds an unknown $1~\rm{kg}$ load to link 3, $0.15~\rm{m}$ from joint 4 (see Fig.~\ref{fig:gz-payload-frames}). The bird flies from the tree, swoops past the branch, and lands at $t=6~\rm{s}$, when the weight of the load is switched on. For the controller, the extra weight is a sudden change in the unknown dynamics $f(\cdot)$ and $g(\cdot)$, i.e., a jump in the model error $w_k$ that enters the lumped disturbance $d_k$.
Fig.~\ref{fig:gz-payload-error} shows the end-effector error of both controllers. Before the landing, both track within $0.3~\rm{mm}$. When the weight comes on, the shoulder joint (joint 2) sags by $1.5~\rm{mrad}$ with the proposed controller and $1.8~\rm{mrad}$ with the baseline. The error peaks at $1.29~\rm{mm}$ (proposed) and $1.57~\rm{mm}$ (baseline). The proposed controller is back below $0.5~\rm{mm}$ after one step ($0.05~\rm{s}$), the baseline after three steps ($0.15~\rm{s}$). Over the $2~\rm{s}$ after the landing, the RMSE for the proposed controller is $0.25$ versus $0.34~\rm{mm}$ for the baseline. Both runs remain safe with the same smallest barrier value $h$ as without the load, and both reach the cutting point and release the branch at $t=11.7~\rm{s}$. The proposed controller reacts faster and with a smaller peak, while the baseline's high-gain proportional law also corrects it quickly.

\subsection{Discussion}

On a realistic simulated arm, the proposed controller reduces the tracking error under the given disturbance magnitude bound compared with a standard CBF-QP, and tolerates a much larger loss of motor strength. Both controllers keep every $h_m\geq 0$ in every run, but the proposed controller keeps the arm farther from the obstacle. In the pruning task, its smallest $h$ stays at $0.052 \rm m^2$ while the disturbance acts, the same as without disturbance, whereas the baseline was pushed down to $0.049\rm m^2$. In the sphere task the smallest $h$ was $0.0502\rm m^2$, equal to the disturbance-free run, against $0.0478\rm m^2$ for the baseline. The gap grows when the disturbance exceeds the design bound ($0.0505\rm m^2$ versus $0.0466\rm m^2$ at $\theta=0.317~\rm{rad/s}$) and under actuator degradation, where the closest approach to the safety distance was $60~\rm{mm}$ for the proposed controller and $8~\rm{mm}$ for the baseline. The prediction-error bound holds in every run, even beyond the conditions the theory assumes. Its costs are a slightly larger error when there is no disturbance and short error peaks when a disturbance starts or stops.

\section{Conclusion}\label{secVII}
We developed a robust data-driven safety-critical controller for unknown nonlinear discrete-time systems under bounded actuator-side additive disturbance. Using only input-state data, the proposed framework combines an incremental one-step predictor with a residual-driven compensation filter to address the disturbance and the model mismatch. An explicit prediction-error bound, which depends on the filter parameters, was incorporated into a robust discrete-time CBF condition to enforce safety. To address limited control authority, we derived conservative affine sufficient conditions and established necessary and sufficient feasibility criteria for individual and simultaneous affine safety constraints under box-constrained inputs. The maximum admissible prediction uncertainty was further characterized, providing a quantitative understanding of the trade-off between prediction uncertainty and safety feasibility. Furthermore, we established uniform ultimate boundedness of the tracking error, explicitly revealing the effects of prediction uncertainty and safety-filter interventions on tracking performance. Physics-based simulations of a six-joint robotic manipulator demonstrated reductions of approximately $79–85\%$ in end-effector tracking RMSE under the prescribed disturbances, together with larger safety margins and improved tolerance to actuator degradation compared with a standard CBF-based controller. Future work will investigate slack-variable-based constraint relaxation, along with extensions to discrete-time high-order CBFs and multi-robot systems.

 \section{APPENDIX}
    \subsection{Proof of Proposition \ref{proposition1} }\label{proof-p1}
    \begin{proof}
        The proof is divided into two parts. One is to show the relationship between one-step prediction error and disturbance estimation error. The other is to derive the prediction error's upper bound.

For the first part, combined the disturbed incremental data model \eqref{eq:predict} and the compensated one-step predictor \eqref{eq:predict-state}, it yields $ x_{k+1}-\hat x_{k+1|k}=d_k-\hat d_k$.
By the definition of the prediction residual $r_{k+1}:=x_{k+1}-\hat x_{k+1|k}$, we have
\begin{align}
    r_{k+1}=d_k-\hat d_k.
\end{align}

    For the second part, by the initialization $\hat{d}_0=0$, we have $\|r_1\|=\|d_0-\hat{d}_0\|=\|d_0\|\leq d^{\max}\leq\rho_1$. For $k\geq1$, using \eqref{eq:d_k}, we have $r_{k+1}=d_k-(1-\beta)\hat{d}_{k-1} - \beta r_{k}$. Adding and subtracting $(1-\beta) d_{k-1}$ on the term $r_{k+1}$, we obtain
    \begin{align*}
        r_{k+1}=&(1-\beta)(d_{k-1}-\hat{d}_{k-1}) + (d_k-d_{k-1}) + \beta (d_{k-1} - r_k).
    \end{align*}
    Since $r_k=x_{k}-\hat{x}_{k|k-1}=d_{k-1}-\hat{d}_{k-1}$, it yields
    \begin{align*}
        r_{k+1}=(1-2\beta)r_k+ d_k- (1-\beta) d_{k-1}.
    \end{align*}
    Taking norms of the above equation, we obtain 
    \begin{align*}
        \|r_{k+1}\| \overset{(s.1)}{\leq}&  \|(1-2\beta) r_k\| + \|d_k- (1-\beta) d_{k-1}\|\\
         \overset{(s.2)}{\leq}& \|(1-2\beta) r_k\| + \|d_k-d_{k-1}\| + \|\beta d_{k-1}\|\\
         \overset{(s.3)}{\leq}& |1-2\beta| \|r_k\| +\Delta d^{\max} + \beta d^{\max},
    \end{align*}
    where $(s.1)$ follows the inequality $\|a+b\|\leq \|a\| + \|b\|$, $(s.2)$ follows the fact that $\|ab\| \leq \|a\| \|b\|$, and $(s.3)$ applies Lemma \ref{lemma-d}. Let $\delta_d=\Delta d^{\max} + \beta d^{\max}$. Then, \eqref{eq:tilde_d} is proved. Furthermore, recursively applying \eqref{eq:tilde_d} for $k\geq 1$ and using $\|r_1\|\leq\rho_1$ yields 
    \begin{align*}
        \|r_{k+1}\| \leq |1-2\beta|^{k} \|r_1\| + \sum_{i=1}^{k} |1-2\beta|^{k-i} \delta_d \\
        \leq |1-2\beta|^{k} \rho_1 + \frac{1-|1-2\beta|^{k}}{1-|1-2\beta|} \delta_d.
    \end{align*}
    Together with the initial bound, it establishes \eqref{eq:r_k} for all $k\geq 0$. Due to $\beta\in (0,1)$, we have $|1-2\beta|\in [0,1)$ and $\lim_{k\rightarrow \infty} \sup \|r_{k+1}\| \leq \frac{\delta_d}{1-|1-2\beta|}$. 
    \end{proof}

    \subsection{Proof of Theorem \ref{eq:theorem2}}\label{proof-th2}
    \begin{proof}
    Recall the disturbed incremental data model in \eqref{eq:predict} and the compensated one-step predictor in \eqref{eq:predict-state}. With $d_k=\hat \phi_{u,k}\Delta u_k^d + w_k$, we have $r_{k+1}=x_{k+1}-\hat{x}_{k+1|k}=d_k-\hat{d}_k$. We define the nominal compensated predictor
    \begin{align*}
    \hat{x}_{k+1|k}^n:= x_k + \hat \phi_{x,k} \Delta x_{k} + \hat \phi_{u,k} \Delta u_k^n  + \hat{d}_k.
    \end{align*}
    Using $e_{k+1}=x_{k+1}-x_{k+1}^*$ and $\hat{e}_{k+1|k}^n=\hat{x}_{k+1|k}^n - x_{k+1}^*$, we obtain
    \begin{align*}
        e_{k+1} =& x_{k+1} - x_{k+1}^* \nonumber \\
        =& \hat{x}_{k+1|k} + r_{k+1} -x_{k+1}^* \nonumber \\
        =& \hat{x}_{k+1|k}^n + \hat \phi_{u,k}\Delta u_k^s + r_{k+1} -x_{k+1}^* \nonumber \\
        =& \hat{e}_{k+1|k}^n + \hat \phi_{u,k}\Delta u_k^s + r_{k+1}.
    \end{align*}
    Define $\xi_{k+1}:=\hat \phi_{u,k}\Delta u_k^s + r_{k+1}$. Then, we obtain
    \begin{align}
        e_{k+1} = \hat{e}_{k+1|k}^n + \xi_{k+1}.
    \end{align}
    Moreover, since $\| \hat \phi_{u,k}\|\leq L_{\phi_u}, \|\Delta u_k^s\|\leq \overline{\Delta u^s},\|r_{k+1}\|\leq \rho_{k+1}\leq \bar{\rho}$, we have $\|\xi_{k+1}\|\leq L_{\phi_u} \overline{\Delta u^s} + \bar{\rho}$. 
    
Next, using $V(e)=e^{\mathrm{T}} P e$ with $P=P^{\mathrm{T}}>0$, for any $\varepsilon>0$, we have
\begin{align*} 
    &V(e_{k+1}) \\
    &=(\hat e_{k+1|k}^n + \xi_{k+1})^{\mathrm{T}} P(\hat e_{k+1|k}^n + \xi_{k+1})\\
    &\overset{(s.1)}{=} (\hat e_{k+1|k}^n)^{\mathrm{T}} P\hat e_{k+1|k}^n + \xi_{k+1}^{\mathrm{T}} P \xi_{k+1} + 2 (\hat e_{k+1|k}^n)^{\mathrm{T}} P \xi_{k+1}\\
    & \overset{(s.2)}{\leq} (1+\varepsilon) [(\hat e_{k+1|k}^n)^{\mathrm{T}} P\hat e_{k+1|k}^n ]+\Bigl(1+\frac{1}{\varepsilon}\Bigr) \xi_{k+1}^{\mathrm{T}} P \xi_{k+1}.
\end{align*}
where $(s.1)$ follows the fact that $(\hat e_{k+1|k}^n)^{\mathrm{T}} P \xi_{k+1}=\xi_{k+1}^{\mathrm{T}} P \hat e_{k+1|k}^n$, and $(s.2)$ follows the Young's inequality, i.e., $2a^{\rm{T}}Pb \leq \epsilon a^{\rm{T}}Pa + \frac{1}{\epsilon}b^{\rm{T}}Pb$, for any $\epsilon >0$. 
In other words,
\begin{align}\label{eq:error}
    V(e_{k+1})\leq (1+\varepsilon)V(\hat e_{k+1|k}^n)+
\Bigl(1+\frac{1}{\varepsilon}\Bigr)V(\xi_{k+1}).
\end{align}
Using $V(\xi_{k+1})\leq c_2\|\xi_{k+1}\|^2$ with $c_2=\lambda_{max}(P)$, we have
\begin{align}\label{eq:V}
    V(e_{k+1})\leq(1+\varepsilon)V(\hat e_{k+1|k}^n)+
\Bigl(1+\frac{1}{\varepsilon}\Bigr)c_2\|\xi_{k+1}\|^2.
\end{align}

Next, by Assumption \ref{ass:nominal}, we know that $V(\hat e_{k+1|k}^n)-V(e_k)\leq -c_3\|e_k\|^2+ \Delta_k^n$. Since $V(e_k)\le c_2\|e_k\|^2$, it follows that
\begin{align*}
    -c_3\|e_k\|^2 \le -\frac{c_3}{c_2}V(e_k),
\end{align*}
and hence 
\begin{align}\label{eq:hate}
    V(\hat e_{k+1|k}^n)\leq \Bigl(1-\frac{c_3}{c_2}\Bigr)V(e_k)+ \Delta_k^n.
\end{align}

Moreover, we know that
\begin{align*}
    \|\xi_{k+1}\|  \overset{(s.1)}{\leq}&  \|\hat \phi_{u,k} \Delta u_k^s \| + \|r_{k+1}\|\\
    \overset{(s.2)}{\leq}&  \|\hat \phi_{u,k} \Delta u_k^s \| +  \rho_{k+1}\\
    \overset{(s.3)}{\leq}& L_{\phi_u} \overline{\Delta u^s} + \rho_{k+1}.
\end{align*}
 where $(s.1)$ follows the inequality $\|a+b\|\leq \|a\| + \|b\|$, $(s.2)$ follows from \eqref{eq:r_k} in Proposition \ref{proposition1}, and $(s.3)$ follows the fact that $\|ab\|\leq \|a\|\|b\|$, $\|\hat \phi_{u,k}\|\leq L_{\phi_u}$ from Assumption \ref{ass4}, and the bounded safety correction increment $\|\Delta u_k^s\| \leq \overline{\Delta u^s}$.
 
Combining \eqref{eq:V} and \eqref{eq:hate} with the bound on $\|\xi_{k+1}\|$, we obtain
\begin{align*}
    V(e_{k+1}) \leq& (1+\varepsilon)\Bigl(1-\frac{c_3}{c_2}\Bigr)V(e_k) \\
    &+ (1+\varepsilon) \Delta_k^n +
\Bigl(1+\frac{1}{\varepsilon}\Bigr)c_2 (L_{\phi_u} \overline{\Delta u^s} +\rho_{k+1})^2.
\end{align*}
Let $\gamma := (1+\varepsilon)\Bigl(1-\frac{c_3}{c_2}\Bigr)$. Then, whenever $\gamma<1$, we have
\begin{align}\label{eq:Ve_recursive}
    V(e_{k+1}) \leq &\gamma V(e_k) + (1+\varepsilon) \Delta_k^n  \nonumber \\
    &+
\Bigl(1+\frac{1}{\varepsilon}\Bigr)c_2 (L_{\phi_u} \overline{\Delta u^s} +\rho_{k+1})^2.
\end{align}
Furthermore, by iteratively applying \eqref{eq:Ve_recursive}, it yields
\begin{align*}
    V(e_k) \leq &\gamma^k V(e_0) + \sum_{i=0}^{k-1} \gamma^{k-1-i} \\
    &\left[ (1+\varepsilon)\Delta_i^n  + \left( 1+\frac{1}{\varepsilon} \right) c_2 (L_{\phi_u} \overline{\Delta u^s} +\rho_{i+1})^2 \right].
\end{align*}
Since $\Delta_k^n$ is a bounded slack variable, we define $\overline{\Delta^n} := \sup_{k \geq 0} \Delta_k^n$. In addition, with \eqref{eq:rho}, 
we have 
\begin{align*}
    \bar\rho=\sup_{k\geq 1}\rho_{k}=
\max\left\{\rho_1,\frac{\Delta d^{\max} + \beta d^{\max}}{1-|1-2\beta|}\right\}.
\end{align*}
Then, it can be inferred that
\begin{align*}
    V(e_k) \leq \gamma^k V(e_0) +\frac{\left(1+\frac{1}{\varepsilon}\right)c_2}{1-\gamma}(L_{\phi_u} \overline{\Delta u^s} +\bar\rho)^2 + \frac{1+\varepsilon}{1-\gamma}\overline{\Delta^n}.
\end{align*}
Finally, using $c_1\|e_k\|^2\le V(e_k)\le c_2\|e_k\|^2$ with $c_1=\lambda_{min}(P)$ and $c_2=\lambda_{max}(P)$,
we obtain \eqref{eq:error-bound}, which shows that $e_k$ is uniformly ultimately bounded.
\end{proof}

\bibliography{references}

@inproceedings{dong2024data,
  title={Data-Driven Safety-Critical Control with High-Order Iterative Control Barrier Function},
  author={Dong, Zi-Yuan and Yu, Xin-Yi and Ou, Lin-Lin and Zhang, Yong-Qi},
  booktitle={IEEE CDC},
  pages={4881--4886},
  year={2024},
  organization={IEEE}
}

@book{xiao2023safe,
  title={Safe autonomy with control barrier functions: theory and applications},
  author={Xiao, Wei and Cassandras, Christos G and Belta, Calin},
  year={2023},
  publisher={Springer}
}

@article{xiong2021data,
  title={Data-driven formation control for unknown MIMO nonlinear discrete-time multi-agent systems with sensor fault},
  author={Xiong, Shuangshuang and Hou, Zhongsheng},
  journal={IEEE Transactions on Neural Networks and Learning Systems},
  volume={33},
  number={12},
  pages={7728--7742},
  year={2021},
  publisher={IEEE}
}

@book{hou2013model,
  title={Model free adaptive control: theory and applications},
  author={Hou, Zhongsheng and Jin, Shangtai},
  year={2013},
  publisher={CRC press}
}

@inproceedings{ahmadi2019safe,
  title={Safe policy synthesis in multi-agent POMDPs via discrete-time barrier functions},
  author={Ahmadi, Mohamadreza and Singletary, Andrew and Burdick, Joel W and Ames, Aaron D},
  booktitle={IEEE CDC},
  pages={4797--4803},
  year={2019},
}

@article{zhang2025safe,
  title={Safe control for nonlinear systems under faults and attacks via control barrier functions},
  author={Zhang, Hongchao and Li, Zhouchi and Clark, Andrew},
  journal={IEEE Transactions on Automatic Control},
  volume={70},
  number={11},
  pages={7334--7349},
  year={2025},
  publisher={IEEE}
}

@article{zheng2024data,
  title={Data-driven safe control of discrete-time non-linear systems},
  author={Zheng, Jian and Miller, Jared and Sznaier, Mario},
  journal={IEEE Control Systems Letters},
  volume={8},
  pages={1553--1558},
  year={2024},
  publisher={IEEE}
}

@article{mitsioni2023safe,
  title={Safe data-driven model predictive control of systems with complex dynamics},
  author={Mitsioni, Ioanna and Tajvar, Pouria and Kragic, Danica and Tumova, Jana and Pek, Christian},
  journal={IEEE Transactions on Robotics},
  volume={39},
  number={4},
  pages={3242--3258},
  year={2023},
  publisher={IEEE}
}

@article{vahidi2025safe,
  title={Safe data-driven predictive control},
  author={Vahidi-Moghaddam, Amin and Chen, Kaian and Zhang, Kaixiang and Li, Zhaojian and Wang, Yan and Wu, Kai},
  journal={IEEE Transactions on Automation Science and Engineering},
  volume={22},
  pages={14422--14435},
  year={2025},
  publisher={IEEE}
}

@article{liu2025resilient,
  title={Resilient Distributed Control for Ensuring Safety and Stability in DC Microgrids Against False Data Injection Attacks},
  author={Liu, Qi and Zhao, Chengcheng and Luo, Xiaoyu and Cheng, Peng and Chen, Jiming},
  journal={IEEE Transactions on Smart Grid},
  volume={16},
  number={6},
  pages={5486-5499},
  year={2025},
  publisher={IEEE}
}

@article{khaledi2023data,
  title={Data-driven safety-certified predictive control for linear systems},
  author={Khaledi, Marjan and Tooranjipour, Pouria and Kiumarsi, Bahare},
  journal={IEEE Control Systems Letters},
  volume={7},
  pages={3687--3692},
  year={2023},
  publisher={IEEE}
}

@article{luppi2024data,
  title={Data-driven design of safe control for polynomial systems},
  author={Luppi, Alessandro and Bisoffi, Andrea and De Persis, Claudio and Tesi, Pietro},
  journal={European Journal of Control},
  volume={75},
  pages={100914},
  year={2024},
  publisher={Elsevier}
}

@article{dong2025robust,
  title={Robust Safety Critical Control of Uncertain Nonlinear Systems with DoS Attacks},
  author={Dong, Yi and Cui, Xiran and Hong, Yiguang and Chen, Jie},
  journal={IEEE Transactions on Automatic Control},
  volume={71},
  number={2},
  pages={871-885},
  year={2025},
  publisher={IEEE}
}

@article{lopez2020robust,
  title={Robust adaptive control barrier functions: An adaptive and data-driven approach to safety},
  author={Lopez, Brett T and Slotine, Jean-Jacques E and How, Jonathan P},
  journal={IEEE Control Systems Letters},
  volume={5},
  number={3},
  pages={1031--1036},
  year={2020},
  publisher={IEEE}
}

@inproceedings{agrawal2017discrete,
  title={Discrete control barrier functions for safety-critical control of discrete systems with application to bipedal robot navigation.},
  author={Agrawal, Ayush and Sreenath, Koushil},
  booktitle={Robotics: Science and Systems},
  volume={13},
  pages={1--10},
  year={2017},
  organization={Cambridge, MA, USA}
}

@inproceedings{jian2023dynamic,
  title={Dynamic control barrier function-based model predictive control to safety-critical obstacle-avoidance of mobile robot},
  author={Jian, Zhuozhu and Yan, Zihong and Lei, Xuanang and Lu, Zihong and Lan, Bin and Wang, Xueqian and Liang, Bin},
  booktitle={IEEE ICRA},
  pages={3679--3685},
  year={2023},
}

@article{della2020data,
  title={Data--driven disturbance observers for estimating external forces on soft robots},
  author={Della Santina, Cosimo and Truby, Ryan Landon and Rus, Daniela},
  journal={IEEE Robotics and Automation Letters},
  volume={5},
  number={4},
  pages={5717--5724},
  year={2020},
  publisher={IEEE}
}

@article{zheng2023robust,
  title={Robust data-driven safe control using density functions},
  author={Zheng, Jian and Dai, Tianyu and Miller, Jared and Sznaier, Mario},
  journal={IEEE Control Systems Letters},
  volume={7},
  pages={2611--2616},
  year={2023},
  publisher={IEEE}
}

@inproceedings{lu2024robust,
  title={Robust data-driven model predictive control via on-policy reinforcement learning for robot manipulators},
  author={Lu, Tianxiang and Zhang, Kunwu and Shi, Yang},
  booktitle={IEEE 7th International Conference on Industrial Cyber-Physical Systems (ICPS)},
  pages={1--6},
  year={2024},
}

@article{dai2020robust,
  title={Robust model predictive tracking control for robot manipulators with disturbances},
  author={Dai, Li and Yu, Yuantao and Zhai, Di-Hua and Huang, Teng and Xia, Yuanqing},
  journal={IEEE Transactions on industrial electronics},
  volume={68},
  number={5},
  pages={4288--4297},
  year={2020},
  publisher={IEEE}
}

@inproceedings{freire2024building,
  title={Building robust control barrier functions from robust maximal output admissible sets},
  author={Freire, Victor and Nicotra, Marco M},
  booktitle={2024 IEEE 63rd Conference on Decision and Control (CDC)},
  pages={8171--8177},
  year={2024},
}

@article{hou2019model,
  title={On model-free adaptive control and its stability analysis},
  author={Hou, Zhongsheng and Xiong, Shuangshuang},
  journal={IEEE Transactions on Automatic Control},
  volume={64},
  number={11},
  pages={4555--4569},
  year={2019},
  publisher={IEEE}
}

@article{luo2023secure,
  title={Secure multi-dimensional consensus algorithm against malicious attacks},
  author={Luo, Xiaoyu and Zhao, Chengcheng and He, Jianping},
  journal={Automatica},
  volume={157},
  pages={111224},
  year={2023},
  publisher={Elsevier}
}

@article{li2026finite,
  title={Finite-time Convergent Control Barrier Functions with Feasibility Guarantees},
  author={Li, Anni and Chen, Yingqing and Cassandras, Christos G and Xiao, Wei},
  journal={arXiv preprint arXiv:2603.22445},
  year={2026}
}

@article{hsu2025statistical,
  title={Statistical guarantees in data-driven nonlinear control: Conformal robustness for stability and safety},
  author={Hsu, Ting-Wei and Tsukamoto, Hiroyasu},
  journal={IEEE Control Systems Letters},
  year={2025},
  publisher={IEEE}
}

@article{luo2026resilient,
  title={Resilient Data-driven Safety-critical Control via Discrete-time Control Barrier Function},
  author={Luo, Xiaoyu and De Castro, Ricardo},
  journal={IEEE Control Systems Letters},
  volume={10},
  pages={2665--2670},
  year={2026},
  publisher={IEEE}
}

@article{luo2024submodularity,
  title={Submodularity-based false data injection attack scheme in multi-agent dynamical systems},
  author={Luo, Xiaoyu and Zhao, Chengcheng and Fang, Chongrong and He, Jianping},
  journal={Automatica},
  volume={160},
  pages={111426},
  year={2024},
  publisher={Elsevier}
}

@inproceedings{ames2019control,
  title={Control barrier functions: Theory and applications},
  author={Ames, Aaron D and Coogan, Samuel and Egerstedt, Magnus and Notomista, Gennaro and Sreenath, Koushil and Tabuada, Paulo},
  booktitle={2019 18th European control conference (ECC)},
  pages={3420--3431},
  year={2019},
  organization={Ieee}
}

@article{ames2016control,
  title={Control barrier function based quadratic programs for safety critical systems},
  author={Ames, Aaron D and Xu, Xiangru and Grizzle, Jessy W and Tabuada, Paulo},
  journal={IEEE transactions on automatic control},
  volume={62},
  number={8},
  pages={3861--3876},
  year={2016},
  publisher={IEEE}
}
\bibliographystyle{IEEEtran}

\end{document}